\documentclass[
reprint,
superscriptaddress,
amsmath,
amssymb,
aps,
physrev,
floatfix,
]{revtex4-2}

\usepackage{graphicx}
\usepackage{dcolumn}
\usepackage{bm}
\usepackage{romannum}
\usepackage{enumitem}
\usepackage{MnSymbol}
\usepackage{multirow}
\usepackage{amsmath, amssymb, amsfonts}
\DeclareMathAlphabet{\mathscript}{U}{BOONDOX-calo}{m}{n}
\usepackage{physics}
\usepackage{comment}
\usepackage{braket}
\usepackage{bbold}
\usepackage{adjustbox}
\usepackage[normalem]{ulem}
\usepackage{xcolor}
\usepackage{hyperref}

\newcommand{\Mbf}[1]{\boldsymbol{#1}} 
 
 \renewcommand{\vec}[1]{\Mbf{#1}}

\newcommand{\Ri}{\text{\Romannum{1}}}
\newcommand{\Rii}{\text{\Romannum{2}}}

\begin{document}
\pagenumbering{arabic}

\title{Calibrating differential quantum sensors:\\ Statistical parameter estimation, theory of accuracy, \\ calibration techniques and precision limits}

\author{David B. Reinhardt}
\email[Corresponding authors email: ]{david.reinhardt@dlr.de; matthias.meister@dlr.de}

\author{Matthias Kracklauer}

\author{Matthias Meister}

\email[Corresponding authors email: ]{david.reinhardt@dlr.de; matthias.meister@dlr.de}

\affiliation{German Aerospace Center (DLR), Institute of Quantum Technologies, Wilhelm-Runge-Straße 10, 89081 Ulm, Germany}

\date{18.12.2026}

\begin{abstract} 
Quantum sensors promise substantial advancements in fundamental physics and  practical applications. 
However, even differential configurations and sensor arrays remain susceptible to technical noise, particularly during field deployment, limiting their achievable performance.  
In this article, we address these limitations and identify the differential sensor's signal-to-noise ratio as the key metric determining accuracy and precision of the extracted relative phase. 
Our findings show that the inaccuracies actually originate from the mismatch between the assumed and underlying true signal-to-noise-ratio. 
Consequently, any differential quantum sensor can be properly calibrated by minimizing this mismatch. 
To this end, we  propose a novel calibration technique allowing to remove inaccuracies and resolve the usual loss of sensitivity near the degenerate
points of the true relative phase. 
The results presented in this article, therefore, have profound implications for characterizing, controlling and correcting measurement errors of differential quantum sensors such as e.g. differential atom interferometers and atomic clock comparisons.
\end{abstract}

\maketitle

\section{Introduction} \label{Intro}
Quantum sensing enables precision metrology by exploiting quantum mechanical phenomena to measure physical quantities with sensitivities that can surpass classical limits \cite{degen2017quantum, pezze2018quantum, demille2024quantum,bastos2026quantum, kantsepolsky2026quantum}. 
Typical quantum sensing platforms include atom interferometers, atomic and optical clocks, Rydberg-atoms, optically pumped magnetometers and nitrogen-vacancy centers in diamond \cite{Budker2007,Cronin2009,Rondin2014,Ludlow2015,Adams2019,Barry2020}.
Within this domain, interferometric quantum sensors constitute a prominent class, mapping external fields and forces onto relative phases of superposed states \cite{cronin2009optics}. 
These sensors are employed in areas including gravimetry and gradiometry \cite{mcguirk2002sensitive,vovrosh2023advances}, timekeeping \cite{bisht2026precision,fortier2026optical}, measurements of the constants of nature \cite{fixler2007atom, rosi2014precision} and shifting the frontier in tests of fundamental physics \cite{buchmueller2023large, ye2024essay, baynham2025prototype}. 
Beyond fundamental science,  quantum sensors offer substantial potential for field-deployable applications \cite{geiger2011detecting,menoret2018gravity, bongs2019taking,Narducci2022,wilhelm2026principles}, including autonomous navigation \cite{canuel2006six,pei2025navigation, li2026quantum}, Earth observation \cite{stray2022quantum, antoni2022detecting} and underground resource exploration \cite{stolz2022squids}. 

In practice, the field deployment of such sensors remains challenging due to dynamic environmental conditions, most notably severe platform vibrations, thermo-mechanical drift and rotational dynamics that can exceed the sensor's dynamic range and wash out the interference signal.
A widely adopted approach to mitigate these limitations is differential sensing, which uses spatially separated quantum sensors to extract small field variations from the phase difference between them, suppressing common-mode noise \cite{snadden1998measurement,bluhm2002clock, mcguirk2002sensitive, jentsch2004hyper,fray2004atomic,le2008limits,zheng2022differential,meister2026magnetometry}. 

Hence, for differential quantum sensing not the individual, potentially very noisy signals are relevant, but the correlated signals that contain the relative phase between the two sensors. 
In order to retrieve this differential phase various techniques such as ellipse fitting or Bayesian parameter estimation \cite{farrell1992phase,Foster2002,stockton2007bayesian,varoquaux2009estimate, Collett2014Part1,fowler2026practical} can be applied.
However, every phase retrieval method exhibits a distinct accuracy
vs. precision trade-off, which can lead to inconsistent estimates for the same underlying signals \cite{Collett2014Part1,Ridley2024,fowler2026practical}. 
In addition, for specific relative phase values the correlated signal yields an ellipse that collapses into a line, which is inherently hard to analyze in the presence of measurement noise and thus leads to systematic bias in relative phase extraction.
Therefore, it is essential to carefully characterize the inaccuracies and uncertainties of relative phase estimation methods to optimize and fully exploit the sensor capabilities \cite{pezze2014quantum, Liuetal2015,bonnin2015characterization,hu2018characterization, young2020half, corgier2025optimized}. 

In this article, we address these limitations and ambiguities by introducing a new calibration technique for differential quantum sensors. 
We identify the sensor's signal-to-noise ratio as the key metric that determines likewise precision and accuracy of the extracted relative phase and other signal parameters. 
In particular, the mismatch between the assumed and the true signal-to-noise ratio leads to inaccuracies in the extraction of the relative phase and contrast. 

The formal relation between the true parameters and actual signal-to-noise ratio on one hand and the estimated parameters and assumed signal-to-noise ratio on the other is described by our newly discovered rules of accuracy. 
These two statistical equations become exact for asymptotically large sample sizes but already yield accurate predictions of the relative phase and contrast bias for experimentally feasible signal sample sizes. 
Furthermore, these findings also provide a new phase and contrast retrieval method based on the statistical moments of the sensor signals. 
In contrast to other methods, this direct statistical estimator allows to explicitly adjust the estimator's assumed signal-to-noise ratio 
within the limits of the given accuracy vs. precision trade-off. 

Finally, we show how to calibrate differential quantum sensors leveraging the statistical phase estimator and the rules of accuracy to extract an accurate estimate of the true signal-to-noise ratio from a series of relative phase measurements. 
The new calibration method effectively removes inaccuracies even from highly noisy signals and successfully overcomes the bottleneck of vanishing sensing sensitivity in presence of strongly correlated and anti-correlated signals. 

\begin{figure*}
   \begin{center}
    \includegraphics[width=\textwidth]{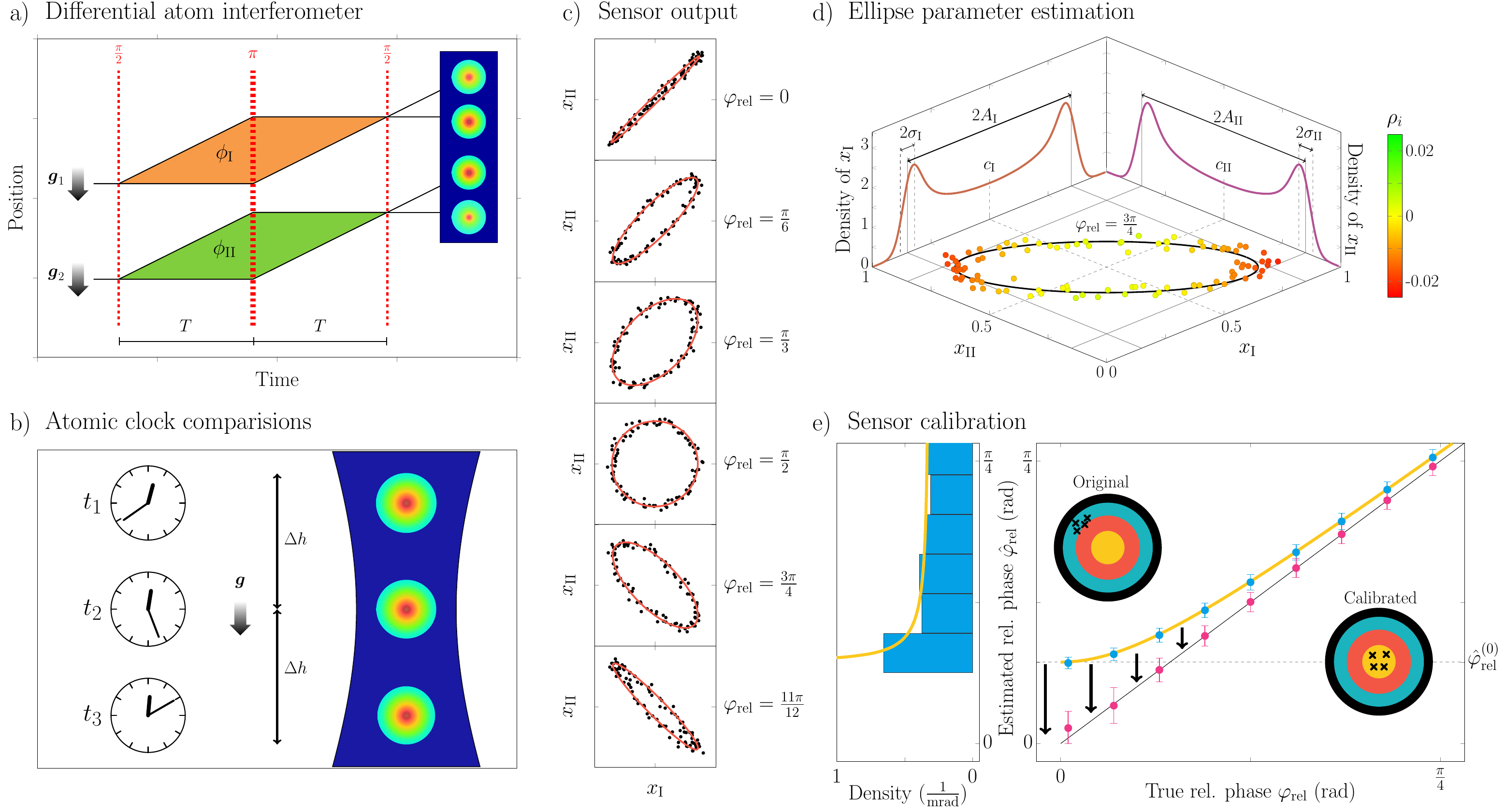}
     \end{center}
    \caption{Calibration and bias correction of differential quantum sensors:
    (a) Scheme of a differential three-pulse Mach-Zehnder interferometer with atoms accumulating phases $\phi_{\text{I}},\phi_{\text{II}}$ during evolution in local gravity fields $\vec{g}_1, \vec{g}_2$ and subsequent imaging of atom populations in four exit ports.
    (b) Sketch of three atom clouds being trapped in an optical lattice to form a multiplexed atom clock, where height differences in the gravitational potential $\vec{g}$ lead to time and phase shifts between the clocks. 
    (c) Data from correlated differential quantum sensors $(x_\Ri, x_\Rii)$ yield varying ellipses depending on the relative phase $\varphi_{\text{rel}} = \phi_{\Rii} - \phi_{\Ri}$. 
    (d) Analysis of ellipse data: ellipse centers $c_\alpha$ (amplitudes $A_\alpha$) with $\alpha = \Ri, \Rii$ are given by the mean (variance) of the individual sensor data with detection noise impacting the steepness of the bimodal distribution. 
    The relative phase is determined by the sum over all correlation values $\rho_i$ indicated by the color code for each data point.
    (e) Histogram of relative phase estimation for repeated measurements of a differential quantum sensor enables to calibrate the sensor and to correct the systematic bias in the relative phase estimation. 
    }
    \label{fig:overview_paper}
\end{figure*}

The concept of our calibration technique is illustrated in Fig.~\ref{fig:overview_paper}, where we show how differential atom interferometers and multiplexed atomic clocks lead to correlated sensor data tracing out differently shaped ellipses which are subsequently analyzed. 
Combining data from several experimental runs allows to calibrate and correct the relative phase estimation and thus provide a more accurate sensor.
Although we motivate our approach with atom interferometers and atomic clocks in mind, the results can directly be applied to other differential quantum sensing platforms and even classical systems that operate with correlated signals can benefit from the new calibration technique. 

The manuscript is structured as follows: In Section~\ref{sec2} we describe the principle of Lissajous mapping in differential sensing with an emphasize on differential atom interferometers and atomic clock comparisons. 
Further, we discuss various noise sources in these systems and motivate the generalized noisy signal model we use throughout this article. 
Section~\ref{sec3} introduces the statistical signal parameter estimation method based on the signal's first and second moments and investigates their performance in the asymptotically large and finite sample limit. 
In Section~\ref{sec4}, we derive and discuss the rules of accuracy for the estimated signal amplitudes and relative phase. 
Based on these findings we develop our calibration method for differential sensors in Section~\ref{sec5} and analyze the calibration performance under laboratory conditions. 
In Section~\ref{sec6} we provide the accuracy and precision limits in terms of the Cramér-Rao bounds of biased and unbiased signal parameter estimators and evaluate the performance of the calibration technique.
The main results are summarized and discussed with respect to their applicability and an outlook in Section~\ref{Conclusion}.
The article is supplemented by several appendices that include additional details of the calculations required for the results presented in the main part of the article.

\section{Differential quantum sensing} \label{sec2}
Quantum sensors based on two-path interference rely on the superposition and interference of two quantum states and how the population of these states evolves over time in the presence of external forces. 
In most cases the relative population in these states follows an oscillatory behavior governed by the quantum mechanical phases of the interfering wave functions.
As a result, the output signal $X_\alpha$ of a quantum sensor can be expressed as
\begin{align}\label{eq:oscillating_sensor_signal}
X_{\alpha} \left( \phi_{\alpha}   \right)   = c_{\alpha} + A_{\alpha}  \cos \left( \phi_{\alpha}   \right) \;,
\end{align}
where $c_{\alpha}$ is the average relative population, $A_{\alpha}$ is the amplitude corresponding to half the contrast of the measurement, and $\phi_{\alpha}$ is the phase difference between the two involved quantum states. 

When two identical quantum sensors $(\alpha = \Ri, \Rii)$ are simultaneously operated their signals are correlated.
By designing the two sensors to share dominant noise sources and systematic effects, their observed phases acquire large common-mode contributions, so the phase difference primarily captures any differential external fields. 
In this case the output signals are given by 
\begin{align}\label{eq:param_ellipse_model}
X_{\Ri}  \left( \phi_{\Ri}  \right) &= c_{\Ri} + A_{\Ri}  \cos \left( \phi_{\Ri}   \right) \nonumber \\
X_{\Rii}  \left( \phi_{\Ri}  \right) &= c_{\Rii} + A_{\Rii} \cos \left( \phi_{\Ri} + \varphi_{\text{rel}} \right) 
\end{align}
where $\varphi_{\text{rel}} = \phi_{\Rii} - \phi_{\Ri}$ is the relative phase difference between the two sensors. 

The correlation between the sensors can be displayed in a parametric plot, where the two output signals from Eqs.~\eqref{eq:param_ellipse_model} are plotted against each other.
In general this visualization results in a Lissajous figure, which takes the form of an ellipse if the signals have identical frequencies, which typically is the case. 
As illustrated in Fig.~\ref{fig:overview_paper}d the ellipse is centered at the point $(c_{\Ri},c_{\Rii})$ and is confined to a rectangle with corners $(c_{\Ri} \pm A_{\Ri}, c_{\Rii} \pm A_{\Rii})$ and edges with lengths $2A_{\Ri}, 2A_{\Rii}$, respectively. 
The relative phase $\varphi_{\text{rel}}$ rotates the ellipse within the confining rectangle and determines its extension along the semi-minor axis.  
When the relative phase approaches the degeneracies at $\varphi_{\text{rel}} = 0 \text{ or } \pi$ the ellipse becomes narrower until it ultimately degenerates into a diagonal line. In contrast to the degeneracy points the signals are resonant at $\varphi_{\text{rel}} = \pi/2$ yielding a perfect circle in case of equal amplitudes. 
Examples for different relative phases are shown in Fig.~\ref{fig:overview_paper}c.

In the following we discuss how the geometric ellipse parameters are connected to the observables and system parameters of differential atom interferometry and atomic clock comparison experiments.

\subsection{Differential atom interferometry}
A standard approach to measure local accelerations with atom interferometry is the Mach-Zehnder interferometer (MZI) sequence, where a cloud of atoms is coherently split, reflected and recombined by resonant laser pulses that drive transitions between different internal or external states of the atoms \cite{berman1997atom}.
Figure~\ref{fig:overview_paper}a shows two such sequences being operated simultaneously. 
Any acceleration $a$ that acts on the atoms during the interferometer imprints a phase that affects the population distribution in the exit ports at the end of the sequence.
For a symmetric MZI with pulse separation time $T$ the population of the excited state at the end of the interferometer is thus given by
\begin{align}
    P^{(e)} = \frac{N}{2} \left[1 - \mathcal{V} \cos\left(\Phi_L - k a T^2\right) \right] \,.
\end{align}
Here $N$ is the number of atoms in the interferometer, $\mathcal{V}$ is the visibility of the signal, $\Phi_L$ contains the laser phases during the pulses and $k$ is the effective wave vector for the transition between ground and excited state.
The relative population $P^{(e)}/(P^{(g)} + P^{(e)})$, where $P^{(g)}$ is the ground state population, can then be mapped to the quantum sensor output, Eq.~\eqref{eq:oscillating_sensor_signal}.

Typical noise sources in atom interferometers are detection or shot noise as well as various forms of phase noise \cite{peters2001high}.
Detection or shot noise arises from statistical read-out errors during imaging of the atom cloud and leads to an offset error of the population which can be problematic at low atom numbers.
Any instabilities of the laser frequency or phase result in fluctuations of $\Phi_L$ and thus can wash out the interference pattern \cite{le2008limits}.
Similarly, platform vibrations result in varying distances between the lasers and the atoms during the interferometer pulses resulting in additional, statistical phase contributions. 

As a consequence, especially in field-deployed situations, vibrations can easily compromise any reliable measurement by completely washing out the interference pattern \cite{becker2018space,bidel2018absolute,Narducci2022}. 
By utilizing external acceleration sensors the vibrations can be tracked and the measurement signals corrected \cite{dos2015differential,langlois2017differential}. 
However, this approach generally has also its limitations. 

An alternative way to overcome phase noise is to consider a differential atom interferometer as depicted in Fig.~\ref{fig:overview_paper}a, where two MZIs are operated simultaneously by the same laser pulses. 
In this way, phase noise enters both interferometer outputs equally and can be treated as a common phase factor. 
Relating the interferometer outputs to Eqs.~\eqref{eq:param_ellipse_model} shows that the relative phase is then given by $\varphi_{\text{rel}} = -\Delta a k T^2$ and directly measures the differential acceleration $\Delta a = a_\Rii - a_\Ri$ between both sensors.

This common-mode noise suppression works well as long as the time delay $\delta t = L/c$ between the two interferometers is much smaller than the vibrational noise time scale $1/f_\epsilon$ and the pulse time $\tau$, where $L$ is the baseline of the differential interferometer, $c$ is the speed of light, and $f_\epsilon$ is the frequency of the platform vibrations.
Most lab or mobile experiments fulfill this condition.
However, very-long-baseline facilities of the 100m-scale or beyond need to consider additional solutions to suppress relative phase noise effects.

Applications for differential MZI setups range from measuring gravity gradients or magnetic field curvatures to testing the universality of free fall and detection of gravitational waves.
Atom interferometers are well suited for these applications since their phase typically scales quadratically with the interferometer time and thus enables extremely sensitive sensors.

\subsection{Atomic clock comparisons}
Precise time keeping with atomic clocks is often based on Ramsey spectroscopy, where two beam splitter pulses are applied to the atoms in order to compare the frequency of their internal transition $\omega$ with the frequency of the probe laser $\omega_L$ \cite{vanier2024quantum}.
Any mismatch between the two frequencies leads to a reduced population of the excited state at the end of the sequence which shows an oscillatory behavior as a function of the frequency difference.
Close to the resonance $\omega_L \approx \omega$, the population is given by
\begin{align}
    P^{(e)} = \frac{P_0}{2} + \frac{C}{2} \cos\left((\omega - \omega_L)T + \Phi_L\right) \,,
\end{align}
where $P_0$ is the maximum population, $C$ is the contrast, $T$ is the time between the pulses and $\Phi_L$ contains any additional phase terms, especially from the laser pulses.
Again, the population matches the standard form of an quantum sensor output, Eq.~\eqref{eq:oscillating_sensor_signal}.

Relevant noise sources for atomic clocks are the phase coherence of the probe laser and thermal noise within the setup which both lead to additional random phase contributions.
This phase noise washes out the resonance and thus limits the precision of the clocks.

When two clocks are compared with each other, their output frequencies are superimposed and the resulting beat signal is analyzed. 
In this case the statistical noise terms of both setups are independent from each other and in general do not cancel.

This situation is different when multiple clocks are realized within one experimental setup and are interrogated simultaneously by a single probe laser.
Recently such experiments have been performed by either comparing different parts of a large atom cloud or by splitting the atoms into several clouds which then are spatially separated through an optical lattice \cite{marti2018imaging, bothwell2022resolving,zheng2022differential}.
The latter scenario is illustrated in Fig.~\ref{fig:overview_paper}b, where the atoms are vertically split such that they are subject to slightly different gravitational potentials resulting in relativistic shifts of their frequencies.
For such multiplexed clocks the phase noise is again a common contribution and cancels out when comparing the relative populations of the individual atom clouds.
Hence, plotting the output signals of two such clocks against each other yields an ellipse, Eqs.~\eqref{eq:param_ellipse_model}, with relative phase $\varphi_{\text{rel}} = \Delta\omega T$ and frequency difference $\Delta\omega = \omega_\Rii - \omega_\Ri$. 
These new synchronous clock comparison methods allow to further improve the understanding of systematic effects in state-of-the-art clocks and to study general relativity on lab scale.

\subsection{Signal and noise model}\label{sec:IIc}
As outlined in the preceding sections, interferometric quantum sensors are mostly affected by interrogation (phase) noise imprinting additional random phases as well as readout (detection) noise inducing errors in the measured populations.
In addition to these technical noise sources, the differential readout is fundamentally limited by quantum projection noise (QPN) with variance $X_{\alpha} (1-X_{\alpha})/N$ where $N$ is the total number of particles. 
In practical sensor applications, however, QPN is typically not the dominant noise source, as it is masked by technical noise \cite{peters2001high}.
Therefore, we do not explicitly consider QPN in our signal model.

Starting from the output signals of a differential quantum sensor, Eqs.~\eqref{eq:param_ellipse_model}, we introduce technical noise by adding different noise terms $\epsilon$ with variance $\sigma$ to each signal parameter:
\begin{align}\label{eq:model_noisy_ellipse}
X_{\Ri}  \left( \phi  \right) &= c_{\Ri} + \epsilon_{c_{\Ri}}  + \left(A_{\Ri} + \epsilon_{A_{\Ri}} \right) \cos \left( \phi \right) \nonumber \\
X_{\Rii} \left( \phi  \right) &= c_{\Rii} + \epsilon_{c_{\Rii}} + \left(A_{\Rii} + \epsilon_{A_{\Rii}} \right) \cos \left( \phi + \varphi_{\text{rel}} + \epsilon_{\varphi_{\text{rel}}} \right).
\end{align}
Here, $\phi= \phi_{\Ri} + \epsilon_{\phi_{\Ri}}$ is the common phase of both signals including the common-mode phase noise term $\epsilon_{\phi_{\Ri}}$ with variance $\sigma^2_{\phi_{\Ri}}$. The phase-noise $\epsilon_{\phi_{\alpha}}$ primarily originates from platform vibrations and laser phase fluctuations while
the differential phase noise $\epsilon_{\varphi_{\text{rel}}} =\epsilon_{\phi_{\Rii} } - \epsilon_{\phi_{\Ri} }$ with variance $\sigma^2_{\varphi_{\text{rel}}}$ typically arises from imperfectly rejected common-mode phase noise and spurious field gradient fluctuations.
Since, differential quantum sensors effectively reject common-mode phase noise and employ dedicated magnetic shielding, differential phase noise is generally negligible compared to other noise sources.
Moreover, even large common-mode phase noise does not impact the correlation analysis, as the phase $\phi$ merely determines the location of signal points on the ellipse without altering its overall shape.

The offset and amplitude of both signals are subject to offset noise $\epsilon_{c_{\alpha}}$ with variance $\sigma_{c_{\alpha}}^2$ and amplitude noise $\epsilon_{A_{\alpha}}$ with variance $\sigma_{A_{\alpha}}^2$, respectively. Whereas offset noise is isotropic, amplitude noise is modulated by the cosine of the phase, see Eqs.~\eqref{eq:model_noisy_ellipse}, increasing in magnitude towards the major vertices of the ellipse.
Both noise types mainly originate from readout errors during the detection process, which we discuss in more detail in Appendix \ref{appendix_A_noisy_signal_model_derivation}.
In addition, imperfect pulses during the interrogation sequence eventually affect the extracted offsets and amplitudes. Nevertheless, these effects are mostly steady between consecutive measurements and do not induce major signal fluctuations within a measurement series.

\subsection{Synthetic data and evaluation method}\label{sec:2.D}
In order to benchmark the new estimators and calibration methods presented in this article, we create synthetic signal data sets based on the model introduced in Eqs.~\eqref{eq:model_noisy_ellipse}. 
For every considered scenario, we therefore, generate $m$ identically, independently distributed (i.i.d.) signal data sets each consisting of $N_\text{data}$ data points, extract the signal parameter and calculate their mean and variance over all $m$ sets. 

For the synthetic data generation we assume that the output of each sensor is dominated by phase noise such that the phase for a single data point is effectively random. 
We model this effect by equally distributing the common phase $\phi$ between $0$ and $2\pi$ which also ensures a proper sampling of the entire ellipse even in case of low number of data points.
This process is important, since most ellipse parameter estimators fail if the ellipse is only partially sampled.
Differential phase noise is not considered due to assumed proper common-mode noise suppression. 

Offset noise is modeled independently for both signals through uncorrelated Gaussian distributions with zero mean and variance $\sigma_{c_{\alpha}}^2$, respectively. 
In order to keep the comparison concise we do not include amplitude noise in the generation of synthetic data as its effect is rather similar to offset noise. 
We have confirmed this behavior for a subset of the presented results \footnote{The direct statistical estimators we introduce in Section~\ref{sec3} explicitly show that amplitude and offset noise have similar effects on the accuracy of the estimated parameters. However, the precision is impacted differently, which will be shown in Section~\ref{sec6}.}. 

For benchmarking the accuracy and precision of our new method, we compare it with well-established ellipse fitting approaches, namely an algebraic and a geometric method. 
The algebraic method by Fitzgibbon \cite{fitzgibbon1999direct} generates reliable results even at the degeneracy points where other algebraic methods struggle to identify the right conic section. 
It relies on minimizing the sum of residuals from the implicit algebraic ellipse equation.

Geometric methods aim to minimize the sum of squared orthogonal distances from every data point to the nearest point on the ellipse fit by adjusting the fit parameters. 
Here, we consider a discretized version, which is discussed in detail in Ref.~\cite{fowler2026practical} and has successfully been utilized in Ref.~\cite{meister2026magnetometry}.
Both methods enable a reasonable fast estimation of the ellipse parameters without requiring additional knowledge about the specific setup or expected noise behavior.

\section{Statistical ellipse parameter estimation}  \label{sec3}
In this section we introduce the statistical ellipse parameter estimation method based on the model for noisy correlated signals discussed in the previous section.
The statistical method, in contrast to the frequently used algebraic, geometric or Bayesian methods, does not require any numerical solver or optimization.
On the contrary, the statistical method simply exploits analytical relations between the first and second centered statistical moments of two output signals and the signal parameters.

For a robust statistical estimation of the ellipse parameters we make the following basic assumptions.
\begin{enumerate}[label=(\roman*)] \label{assumptions}
    \item Any noise channel is modeled by independently, identically distributed (i.i.d.) zero mean Gaussian noise. Further, different noise types, e.g. offset and amplitude noise, are statistically independent and therefore also uncorrelated.\label{assumption1}
    \item The noise levels in each channel remain constant over time. Consequently, there are no time-dependent drifts of noise levels. \label{assumption2}
    \item The ellipses traced out by two signals are sampled approximately uniformly over all phase values, such that there are no solitary sampled arc segments or large gaps between two consecutive phase values. \label{assumption3}
\end{enumerate}

\subsection{Asymptotically large sample size}
Given a large number of signal points the corresponding statistical moments yield asymptotically exact analytical relations for the true signal parameters and underlying noise distribution parameters. 
In case of our ellipse model, Eqs.~\eqref{eq:model_noisy_ellipse}, the first and second centered moments provide a straightforward link to the ellipse centers and amplitudes. 
The first statistical moments are the expectation values 
of the signals  
\begin{align} \label{eq:signal_Exp_Value}
 \left\langle  X_{\alpha} \right\rangle  &= c_{\alpha} 
\end{align}
which average out all noise contributions and are equivalent to the ellipse centers $c_{\alpha}$ with $\alpha = \Ri, \Rii$.

The second statistical moments are the variances
\begin{align}\label{eq:signal_variance}
\left( \Delta X_{\alpha}  \right)^2  &=   \left\langle  \left(\delta X_{\alpha}\right)^2  \right\rangle \nonumber \\
&= \frac{A_{\alpha}^2}{2} + \sigma_{\alpha}^2
\end{align}
which are calculated from the expectation value of the squared  deviation from the mean $\left(\delta X_{\alpha} \right)^2 = \left(X_{\alpha}  - \langle X_{\alpha}  \rangle\right)^2 $. 
In the asymptotic limit the variance is determined by the signal amplitude $A_{\alpha}$ and the generalized noise variance $\sigma_{\alpha}^2 = \sigma_{c_{\alpha}}^2  + \sigma_{A_{\alpha}}^2 /2$. Here, $\sigma_{c_{\alpha}}^2$ is the offset noise variance and $\sigma_{A_{\alpha}}^2$ is the amplitude noise variance which is scaled by a factor $1/2$ due to the cosine of the output signal.
Hence, as already discussed in the previous section, offset noise and amplitude noise influence the ellipse parameter estimation in a similar way.

The relative phase $\varphi_{\text{rel}}$ of the two signals first appears in the mixed second central moment, the covariance
\begin{align} \label{eq:signal_covariance_resid_phase_noise}
\mathrm{cov} \left( X_{\Ri}, X_{\Rii} \right) &=  \langle \delta X_{\Ri} \delta X_{\Rii}\rangle \nonumber \\  
   &=\frac{A_{\Ri} A_{\Rii}}{2}      \cos \left(  \varphi_{\text{rel}}\right)  \exp \left(- \frac{\sigma^2_{\varphi_{\text{rel}}} }{2}  \right)
\end{align}
which is exponentially damped by the relative phase noise variance $\sigma^2_{\varphi_{\text{rel}}}$. 
In most cases the damping is negligible because the relative phase noise in minimized through the common-mode noise suppression of the setup.

\begin{table}[t]
\caption{\label{tab:notation_summary} Summary of notation}
\begin{ruledtabular}
\begin{tabular}{lll}
Symbol & Domain & Meaning \\
\colrule
Parameter & & \\
$\theta$, $\hat{\theta}$  & $\mathbb{R}$ & True / estimated parameter \\
$\hat{\theta}^{c} $ & $\mathbb{R}$ & Calibrated parameter \\
\colrule 
Signal & & \\
$\alpha$ & $\Ri, \Rii $ & Signal index  \\
$X_{\alpha}$ & $\mathbb{R}$  & Continuous theory signal \\
$x_{\alpha}$ & $\mathbb{R}$  & Discrete observed signal \\
$\phi_{\alpha}$ & $\left[0, 2\pi \right)$  & True phase of signal  \\
$\varphi_{\text{rel}}$ & $\left[0, 2\pi \right)$  & True relative phase of signals  \\
$c_{\alpha}$ & $\mathbb{R}$  & True signal offset \\ & & and ellipse center point  \\ 
$A_{\alpha}$ & $\mathbb{R}^+$  & True signal amplitude \\
& & and half signal visibility  \\
$N$ &  $\mathbb{N}$  &  Number of particles\\
\colrule
\multicolumn{2}{l}{Noise and fluctuations} & \\
$\epsilon_{\theta}$ & $\mathbb{R}$ & Additive noise of parameter $\theta$ \\
$\sigma^2_{\theta}$, $\hat{\sigma}^2_{\theta}$ & $\mathbb{R}^+$ & True / estimated noise variance \\ & &of parameter $\theta$ \\
$N_{\text{data}}$ &  $\mathbb{N}$  &  Signal sample size, No. of shots \\
$m$ &  $\mathbb{N}$  &  Number of independent \\
& & signal series measurements \\
\colrule
\multicolumn{2}{l}{Statistical measures} & \\
$\delta \mathcal{A} $ &  $\mathbb{R}$  &  Centered fluctuations\\
& &  of arbitrary quantity $\mathcal{A}$ \\
$\left\langle \mathcal{A} \right\rangle$, $\left( \Delta  \mathcal{A}\right)^2$  & $\mathbb{R}$ & Expectation value / variance  \\
& & of arbitrary quantity $\mathcal{A}$ \\
$\mathrm{cov} \left( \mathcal{A}, \mathcal{B} \right) $ & $\mathbb{R}$  & Covariance between $\mathcal{A}$ and $ \mathcal{B}$ \\
$\rho_{\mathcal{A}, \mathcal{B}} $ & $\left[-1, 1 \right]$  &  Correlation coefficient 
between \\
& & $ \mathcal{A}$ and $ \mathcal{B}$ \\
\colrule
Accuracy theory & & \\
$\gamma$ & $\left[0, 1 \right]$ & True bias index  \\
$\hat{\gamma}$ & $\left[0, 1 \right], \mathbb{R}^+$ & Bias index of estimation method \\
$\hat{\gamma}^c$ & $\left[0, 1 \right]$ & Calibrated bias index \\
\end{tabular}
\end{ruledtabular}
\end{table}

Next, we combine all three second statistical moments, Eqs.~\eqref{eq:signal_variance} and \eqref{eq:signal_covariance_resid_phase_noise}, into a unit free and normalized quantity, the correlation coefficient
\begin{align} \label{eq:signal_correlation_coefficient}
   \rho_{{\Ri},{\Rii}} &= \frac{\mathrm{cov} \left( X_{\Ri}, X_{\Rii} \right)}{\Delta X_{\Ri} \Delta X_{\Rii}} \nonumber \\
   &= \gamma \cos \left(\varphi_{\text{rel}} \right),
\end{align}
where 
\begin{align} \label{eq:gamma_Def}
\gamma   &= \xi \exp \left(- \frac{\sigma^2_{\varphi_{\text{rel}}} }{2}  \right) 
\end{align}
with
\begin{align} \label{eq:xi_Def}
\xi   &= \frac{1 }{ \sqrt{\left(1 + \frac{2}{\mathrm{SNR}_{\Ri}^2} \right) \left( 1 + \frac{2}{\mathrm{SNR}_{\Rii}^2} \right)}} .
\end{align}
Here $\gamma$ and $\xi$ are coefficients ranging between zero and one that include the contributions from all noise sources with $\mathrm{SNR}_\alpha = A_{\alpha} / \sigma_{\alpha}$ being the signal-to-noise-ratio.
In addition, the correlation coefficient $\rho_{{\Ri},{\Rii}}$ ranges between -1 and +1 with its absolute value being always smaller than one.

Interestingly, these relations can be used to obtain a bound for the signal-to-noise ratio.
Starting from Eq.~\eqref{eq:signal_correlation_coefficient} we immediately find $\rho_{{\Ri},{\Rii}} \leq \gamma \leq \xi$. 
When considering equal values for the signal-to-noise ratios 
in Eq.~\eqref{eq:xi_Def} we obtain the lower bound
\begin{align} \label{eq:SNR_lower_bound}
 \mathrm{SNR}_{\alpha} \geq \sqrt{\frac{2  \abs{ \rho_{{\Ri},{\Rii}}}}{1-   \abs{  \rho_{{\Ri},{\Rii}}}}}.
\end{align}
Due to the cosine term in Eq.~\eqref{eq:signal_correlation_coefficient} the right-hand-side of Eq.~\eqref{eq:SNR_lower_bound} depends on the relative phase $\varphi_{\text{rel}}$.
Hence, the bound is zero for $\varphi_{\text{rel}} = \pi/2$ and grows towards the degeneracies, where the equality sign holds.

\subsection{Finite sample size}
In real experiments the number of available data points can vary a lot depending on the application and environment. 
While in some campaigns large data sets with up to $10^4$ points per ellipse are recorded, other setups work with $10^2$ points per ellipse or less.
Nevertheless, the asymptotically exact relations derived in the previous section can be applied to finite sample sizes and thus allow to construct an efficient estimator as we will show in the following.
For the sake of clarity, we use a hat symbol (e.g. $\hat{A}$ for the amplitude) to denote an estimator or an estimated value based on a finite sample size throughout the paper.
As opposed to this, parameters without a hat (e.g. $A$) represent the associated true values in the asymptotic limit. 
Table~\ref{tab:notation_summary} shows the full details of our notation.

We start with a finite sample of $N_\text{data}$ paired observations $\left( x_{\Ri},x_{\Rii} \right) = \left\lbrace \left(x_{\Ri,i},x_{\Rii,i}\right)\right\rbrace_{i=1}^{N_\text{data}}$ from the underlying theoretical populations $X_{\Ri} \left( \phi \right), X_{\Rii} \left( \phi \right)$ and use it to calculate the sample statistical moments which are then solved for the ellipse parameters.
In case of the ellipse center we directly obtain from Eq.~\eqref{eq:signal_Exp_Value} the relation
\begin{align} \label{eq:signal_sample_offset_est} 
\hat{c}_{\alpha} &=\left\langle  x_{\alpha} \right\rangle .
\end{align}

For the signal amplitude we invert the asymptotic equation for the variance, Eq.~\eqref{eq:signal_variance}, which leads to the relation
\begin{align} \label{eq:signal_sample_vis_est}  
\hat{A}_{\alpha} &= \sqrt{2 \left(\Delta x_{\alpha} \right)^2 - 2 \hat{\sigma}^2_{\alpha}} \nonumber \\
&= \sqrt{2} \Delta x_{\alpha} - \frac{\hat{\sigma}_{\alpha}^2}{\sqrt{2} \Delta x_{\alpha}} + \mathcal{O} \left( \hat{\sigma}_{\alpha}^4 \right) . 
\end{align}
In the second line we have performed a Taylor expansion in the estimated general noise variance $\hat{\sigma}_{\alpha}$ to clearly see how the amplitudes depend on the noise.

Finally, by solving Eq.~\eqref{eq:signal_covariance_resid_phase_noise} for the relative phase we obtain the relation
\begin{align}  \label{eq:signal_sample_Dphi_est} 
\hat{\varphi}_{\text{rel}}  &= \arccos \left(\frac{ \hat{\rho}_{{\Ri}, {\Rii}}  \exp \left(\frac{\sigma^2_{\varphi_{\text{rel}}} }{2}  \right)}{\sqrt{\left( 1- \frac{\hat{\sigma}_{\Ri}^2}{\left( \Delta x_{\Ri} \right)^2} \right) \left( 1- \frac{\hat{\sigma}_{\Rii}^2}{\left( \Delta x_{\Rii} \right)^2} \right)}}  \right) \nonumber  \nonumber \\
&= \arccos \left(\hat{\rho}_{{\Ri}, {\Rii}}  \right) \nonumber \\
&-  \frac{\hat{\rho}_{{\Ri}, {\Rii}} }{\sqrt{1-\hat{\rho}_{{\Ri}, {\Rii}} ^2}} \left(\frac{\hat{\sigma}_{\Ri}^2}{ \left( \sqrt{2} \Delta x_{\Ri} \right)^2} + \frac{\hat{\sigma}_{\Rii}^2}{ \left( \sqrt{2} \Delta x_{\Rii} \right)^2 } \right)  \nonumber  \\
 &- \frac{\hat{\rho}_{{\Ri}, {\Rii}} }{\sqrt{1-\hat{\rho}_{{\Ri}, {\Rii}} ^2}} \frac{\sigma^2_{\varphi_{\text{rel}}}}{2}  + \mathcal{O} \left(\hat{\sigma}_{\Ri}^2 \hat{\sigma}_{\Rii}^2, \hat{\sigma}_{\alpha}^2 \sigma^2_{\varphi_{\text{rel}}} \right)  
\end{align}
which we have expanded to second order in $\hat{\sigma}_{\alpha}^2 $ and $ \sigma^2_{\varphi_{\text{rel}}}$ starting from the second line.
The estimators, Eqs.~\eqref{eq:signal_sample_offset_est}, \eqref{eq:signal_sample_vis_est} and \eqref{eq:signal_sample_Dphi_est} are exact and properly take into account all relevant noise sources. 
Hence, if the noise levels for a given setup are known or can be estimated, the above equations can be used to precisely obtain the ellipse parameters.
One approach to obtain the generalized noise variance $\sigma_\alpha^2$ is to fit the histogram data of each sensor output as illustrated in Fig.~\ref{fig:overview_paper}d, \cite{geiger2011detecting, pelluet2025atom}.
However, in practice, this approach requires sufficient data in order to estimate the noise well enough.

\subsection{Direct statistical estimator}
Fortunately, already the zeroth order terms of Eqs.~\eqref{eq:signal_sample_offset_est}, \eqref{eq:signal_sample_vis_est} and \eqref{eq:signal_sample_Dphi_est}, which are independent of the noise, can be used to achieve a good estimate of the ellipse center, amplitude and relative phase. 
We therefore introduce the direct statistical estimator ($\text{DSE}^{(0)}$)
\begin{align} \label{eq:signal_sample_ellipse_param_est} 
\hat{c}_{\alpha}^{(0)} &=  \frac{1}{N_\text{data}} \sum_{i=1}^{N_\text{data}} x_{\alpha,i}  \\
\hat{A}_{\alpha}^{(0)} &=  \sqrt{ \frac{2}{N_\text{data}-1} \sum_{i=1}^{N_\text{data}} \left(\delta x_{\alpha,i} \right)^2 } \label{eq:signal_sample_amp_est}  \\
\hat{\varphi}_{\text{rel}}^{(0)} &=  \arccos\left(\dfrac{\sum\limits_{i=1}^{N_\text{data}} \delta x_{\Ri,i}\delta x_{\Rii,i}}{\sqrt{  \sum\limits_{i=1}^{N_\text{data}} \left(\delta x_{\Ri,i} \right)^2 \sum\limits_{i=1}^{N_\text{data}} \left(\delta x_{\Rii,i} \right)^2 }} \right)    \label{eq:signal_sample_rel_phase_est}
\end{align}
where the index $(0)$ indicates that it is based on the zeroth order terms of Eqs.~\eqref{eq:signal_sample_offset_est}, \eqref{eq:signal_sample_vis_est} and \eqref{eq:signal_sample_Dphi_est}.
Effectively, the ellipse center is estimated by the mean, the amplitude by the variance and the relative phase by the correlation coefficient of the data points, respectively. 

\begin{figure}[]
\centering
\includegraphics[width=\columnwidth]{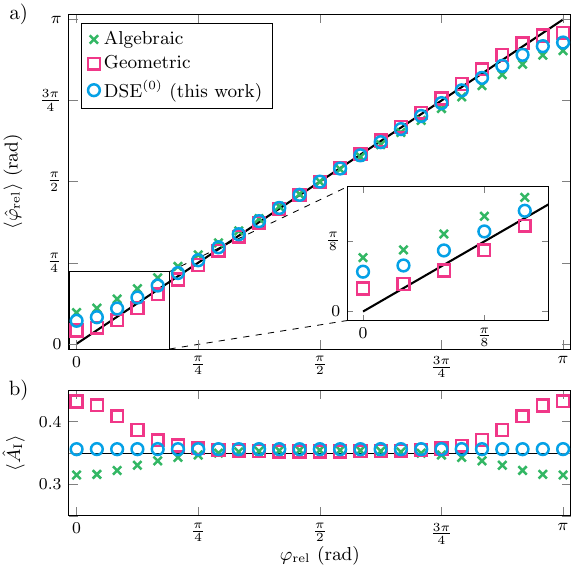}
    \caption{Performance of the direct statistical estimator $\text{DSE}^{(0)}$ defined in Eqs.~\eqref{eq:signal_sample_ellipse_param_est}-\eqref{eq:signal_sample_rel_phase_est} (blue circles) compared with an algebraic (green crosses) and geometric (red squares) ellipse fitting method, see section~\ref{sec:2.D}. 
    Black lines indicate true values. 
    (a) Mean estimated relative phase $\langle \hat{\varphi}_{\text{rel}}\rangle$ as a function of the true relative phase $\varphi_{\text{rel}}$ showing good performance over a wide range of values. 
    Close to the degeneracies at $\varphi_{\text{rel}} = 0$ and $\pi$ a systematic bias emerges for every method, see inset.
    (b) Mean estimated amplitude $\langle \hat{A}_\Ri\rangle$ as a function of the true relative phase demonstrating that the $\text{DSE}^{(0)}$ accurately estimates the amplitudes with minimal bias even at the degeneracies, whereas the algebraic and geometric methods exhibit relevant deviations.
    The results are based on $10^4$ synthetic signal data sets generated for 25 equally-spaced values of $\varphi_{\text{rel}}$ each with sample size $N_\mathrm{data}=100$, equal amplitudes $A_{\Ri}=A_{\Rii} = 0.35$, equal offsets $c_{\Ri}=c_{\Rii} = 0.5$ and offset noise standard deviation of $\sigma = 0.04$.
    }
    \label{fig:DSE_vs_algeb_vs_geo}
\end{figure}

We evaluate the performance of the new estimator by comparing it to standard algebraic and geometric ellipse fitting methods with synthetic data as outlined in section~\ref{sec2}. 
Figure~\ref{fig:DSE_vs_algeb_vs_geo}a shows that all methods perform well in estimating the relative phase around $\varphi_{\text{rel}} = \pi/2$ and acquire a systematic bias when approaching the degeneracies at $0$ and $\pi$.
Our method performs better than the algebraic method and slightly worse than the geometric method when estimating the relative phase.
For the amplitudes our method shows almost no bias even at the degeneracies as shown in Fig.~\ref{fig:DSE_vs_algeb_vs_geo}b.
In contrast, both the algebraic and geometric method strongly deviate from the true value when approaching the degeneracies.
The estimation of the ellipse centers leads to almost no deviations from the true values across all three methods and is not shown here.

As a result, we propose to use the $\text{DSE}^{(0)}$ as a true alternative to algebraic and geometric methods, especially since the computational effort of the statistical method is almost negligible.
In addition, for applications where an accurate estimation of the amplitudes close to the degeneracies is important, the statistical method by far outperforms existing approaches and thus allows an overall more reliable analysis.

\section{Rules of accuracy in Lissajous parameter estimation} \label{sec4}
In this section we derive the rules of accuracy for the estimated relative phase and amplitudes. 
These asymptotically exact equations inherently relate the mean estimates from finite sample sizes to their underlying true values and thus fundamentally explain the origin of bias in ellipse parameter estimation.
Most interestingly, the systematic bias is mainly not caused by effects from finite sample size but follows from the discrepancy between the estimators implicitly assumed signal-to-noise ratio and the true signal-to-noise ratio. 

The central assumptions for this derivation are the equivalence of the true correlation coefficient $\rho_{{\Ri}, {\Rii}}$ and the mean estimated correlation coefficient
\begin{align} \label{eq:assumpt_unbiased_corr_coeff} 
\left\langle  \hat{\rho}_{{\Ri}, {\Rii}} \right\rangle   &= \rho_{{\Ri}, {\Rii}}
\end{align} 
as well as the equivalence of the true variance $\left(\Delta X_{\alpha}\right)^2$ and the mean estimated variance
\begin{align}  \label{eq:assumpt_unbiased_variance} 
     \left\langle \left( \Delta x_{\alpha} \right)^2 \right\rangle   &= \left(\Delta X_{\alpha}\right)^2
\end{align}
in the asymptotic limit, respectively.  
In other words, we assume that the sample correlation coefficient and sample amplitude are unbiased estimators of the underlying true values. 
This assumption is reasonable as long as our basic assumptions introduced in Sec.~\ref{sec3} are fulfilled.

\subsection{First rule of accuracy}

\subsubsection{Asymptotically large sample size}
For output signals with an asymptotically large sample size the variance of the estimated correlation coefficient approaches zero and one can therefore drop the expectation value in Eq.~\eqref{eq:assumpt_unbiased_corr_coeff}. 
By additionally inserting the asymptotically exact relation from Eq.~\eqref{eq:signal_correlation_coefficient} for the estimated and true correlation coefficient, we arrive at the first rule of accuracy
\begin{align}\label{eq:asymptotic_limit_bias_rule_dp}
 \hat{\gamma} \cos \left(\hat{\varphi}_{\text{rel}} \right)  &= \gamma \cos \left(\varphi_{\text{rel}} \right) .
\end{align}
Here, $\hat{\gamma}$ and $\gamma$ are defined in Eq.~\eqref{eq:gamma_Def} and are nonlinear, symmetric functions of the estimated (true) signal-to-noise ratios $\widehat{\mathrm{SNR}}_{\alpha}$ ($\mathrm{SNR}_{\alpha}$) as well as the estimated (true) relative phase noise standard deviations $\hat{\sigma}_{\varphi_{\text{rel}}}$ ($\sigma_{\varphi_{\text{rel}}}$), respectively. 
Due to the close formal analogy of the first rule of accuracy and Snell's law of refraction in optics when applied to the complementary angle of incidence we chose to refer to $\gamma$ and $\hat{\gamma}$ as bias indices 
\footnote{In this analogy the glancing angle $\theta_1^C = \frac{\pi}{2} -\theta_1 $ corresponds to the true relative phase $\varphi_{\text{rel}} $ and the complementary angle of refraction $\theta_2^C$ to the (mean) estimated relative phase $\left\langle\hat{\varphi}_{\text{rel}} \right\rangle$. 
Moreover, the angle of deviation $\delta = \theta_2^C- \theta_1^C$ corresponds to the relative phase bias $\delta = \hat{\varphi}_{\text{rel}} - \varphi_{\text{rel}} $ and the relative phase estimate at the degeneracy $\hat{\varphi}_{\text{rel},0}$ matches the complementary critical angle $\theta_{\text{rel}}^{\text{crit.}}$.}.

Consequently, the bias of the estimated relative phase can be calculated from Eq.~\eqref{eq:asymptotic_limit_bias_rule_dp} and is given by the relation
\begin{align}\label{eq:rel:phase:bias:asymptotic}
   \hat{\varphi}_{\text{rel}}  -\varphi_{\text{rel}} = \arccos \left( \frac{\gamma}{\hat{\gamma} }  \cos \left(\varphi_{\text{rel}} \right) \right) -\varphi_{\text{rel}}.
\end{align}
Clearly, there is no bias at $\varphi_{\text{rel}} = \pi/2$ and its absolute value grows towards the degeneracies at $\varphi_{\text{rel}} = 0$ and $\pi$, where it attains the maximum value $|\hat{\varphi}_{\text{rel},0}| = \arccos \left(\gamma / \hat{\gamma} \right)$.
For $0 \leq \varphi_{\text{rel}} < \pi/2$ the bias is positive if $\hat{\gamma} > \gamma $ and negative if $\hat{\gamma} < \gamma$, while it is exactly the opposite for $\pi/2 < \varphi_{\text{rel}} \leq \pi$.

Interestingly, the bias completely vanishes for all relative phase values if $\hat{\gamma} = \gamma$ which corresponds to a perfectly estimated bias index.
Hence, the inherent inaccuracies in estimating the relative phase of an ellipse are caused by the discrepancy between the estimators assumed bias index $\hat{\gamma}$ and the true bias index $\gamma$, or more specifically, by the discrepancy between the assumed and true signal-to-noise ratios. 
It is therefore of particular importance to understand what implicit bias index a given estimator assumes and how the signal-to-noise ratios are generated.
As we will show in Sec.~\ref{sec5}, these findings can be used to construct a calibrated estimator, where $\hat{\gamma} \approx \gamma$ such that most of the bias can be corrected.

\begin{figure}[t]
\centering
\includegraphics[width=\columnwidth]{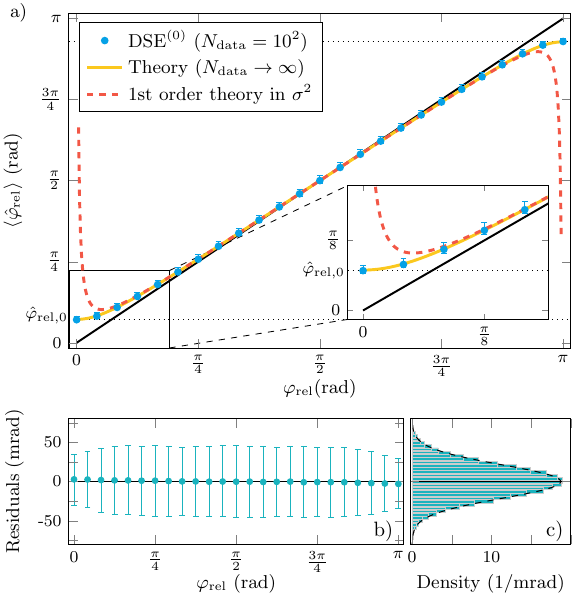}
    \caption{Relative phase estimates of the direct statistical estimator $\text{DSE}^{(0)}$ compared to theory predictions.
    (a) Mean estimated relative phase $\langle \hat{\varphi}_{\text{rel}} \rangle$ as a function of the true relative phase $\varphi_{\text{rel}}$. 
    The mean estimates obtained from $\text{DSE}^{(0)}$, Eq.~\eqref{eq:signal_sample_rel_phase_est}, (blue circles with 2$\sigma$-confidence bounds) 
    perfectly match the prediction by the first rule of accuracy, Eq.~\eqref{eq:rel:phase:bias:asymptotic}, (solid yellow line) even at the degeneracies, where $\hat{\varphi}_{\text{rel},0} = 0.226 \text{ rad}$.
    The first-order approximation of the exact theory in the true noise variance $\sigma^2$ (dashed orange line), Eq.~\eqref{eq:bias_first_order_in_variance}, diverges at the degeneracies.
    (b) Mean residuals and 2$\sigma$-confidence bounds (cyan)  of the estimates $ \hat{\varphi}_{\text{rel}} $ to the theory curve showing a slightly reduced variance at the degeneracies. 
    (c) Histogram of the residuals (cyan) fitted by a Gaussian (dashed black line) yielding an offset of $0.2 \text{ mrad}$ and a standard deviation of $21 \text{ mrad}$. 
    The data sets and parameters are identical to those of Fig.~\ref{fig:DSE_vs_algeb_vs_geo}.
    }
    \label{fig:first_rule_of_accuracy}
\end{figure}

In Fig.~\ref{fig:first_rule_of_accuracy}a we see that the mean estimates of the $\text{DSE}^{(0)}$ from a finite signal sample closely follow the prediction of the first rule of accuracy given by Eq.~\ref{eq:rel:phase:bias:asymptotic}. 
For comparison, if we consider only the first order approximation of Eq.~\eqref{eq:rel:phase:bias:asymptotic} in the noise variance $\sigma^2$, see Eq.~\eqref{eq:bias_first_order_in_variance} derived in Appendix ~\ref{appendix_B}, the behavior of the mean estimates around $\varphi_{\text{rel}} =\pi/2$ can still be described accurately. 
However, this approximated theory curve diverges towards the degeneracies and thus cannot properly explain the associated systematic bias.
It is therefore important to fully consider the influence of the noise terms to predict the bias behavior.  
At the same time, finite size effects seem to have a minor impact on the quality of the estimation. 
In the next subsection we closer investigate why and how the first rule of accuracy can be applied for finite signal sample sizes.

\subsubsection{Finite samples sizes}
In case of finite sample sizes of the output signals the expectation value of the estimated correlation coefficient on the left hand side of Eq.~\eqref{eq:assumpt_unbiased_corr_coeff} has to be evaluated explicitly which yields the relation
\begin{align}\label{eq:finite_limit_bias_rule_dp}
\left\langle  \hat{\rho}_{{\Ri}, {\Rii}} \right\rangle   = \left\langle\hat{\gamma} \cos \left(\hat{\varphi}_{\text{rel}} \right)  \right\rangle .
\end{align}
However, an exact, closed form evaluation of the expectation value 
is not feasible and we therefore resort to the second order multivariate delta method. 
In close analogy to a multidimensional Taylor series, the delta method approximates expectation values of functions of random variables by expanding them around their means and expressing the result as a power series of central moments. 
In our case we expand the right hand side of Eq.~\eqref{eq:finite_limit_bias_rule_dp} to second order around the mean inverse signal-to-noise ratios $\left\langle \widehat{\mathrm{SNR}}_{\Ri}^{-1}\right\rangle, \left\langle \widehat{\mathrm{SNR}}_{\Rii}^{-1}\right\rangle$, the mean  relative phase noise standard deviation $\left\langle \hat{\sigma}_{\varphi_{\text{rel}}} \right\rangle$ and the mean relative phase $\left\langle\hat{\varphi}_{\text{rel}} \right\rangle$. 
For convenience we define $\hat{\mathbf{s}} = \left(\widehat{\mathrm{SNR}}_{\Ri}^{-1},  \widehat{\mathrm{SNR}}_{\Rii}^{-1}, \hat{\sigma}_{\varphi_{\text{rel}}} \right)^T$ and use the Einstein sum notation, where any index $\mu, \nu =1,2,3 $ that appears exactly twice in any term is summed over. 
Eventually, we obtain the expression
\begin{align} \label{eq:finite_bias_rule_dp_expansion}
    \langle  \hat{\gamma} & \cos  \left(\hat{\varphi}_{\text{rel}} \right) \rangle \nonumber  \\
    &\approx \hat{\gamma} \left( \left\langle  \hat{\mathbf{s}} \right\rangle \right)\cos \left(\left\langle\hat{\varphi}_{\text{rel}} \right\rangle\right)  \nonumber \\
     &- \frac{1}{2} \hat{\gamma} \left( \left\langle  \hat{\mathbf{s}} \right\rangle \right) \cos \left(\left\langle\hat{\varphi}_{\text{rel}} \right\rangle\right) \left( \Delta \hat{\varphi}_{\text{rel}} \right)^2 \nonumber \\
    & -  \sin \left(\left\langle\hat{\varphi}_{\text{rel}} \right\rangle\right)  \partial_{\mu}\hat{\gamma} \left( \left\langle  \hat{\mathbf{s}} \right\rangle \right)\mathrm{Cov} \left( \hat{\mathbf{s}},\hat{\varphi}_{\text{rel}}  \right)_{\mu}   \nonumber \\
      &+ \frac{1}{2} \cos \left(\left\langle\hat{\varphi}_{\text{rel}} \right\rangle\right)  \partial_{\mu}  \partial_{\nu}\hat{\gamma} \left( \left\langle  \hat{\mathbf{s}} \right\rangle \right)\mathrm{Cov} \left( \hat{\mathbf{s}}  \right)_{\mu \nu}.  
\end{align}
Here, $\partial_{\mu}=\partial / \partial\hat{s}_{\mu}$ is the first-order partial derivative with respect to the $\mu$-th component $\hat{s}_{\mu}$, $\partial_{\mu}  \partial_{\nu} = \partial / \partial\hat{s}_{\mu} \partial\hat{s}_{\nu}$ is the second-order partial derivatives 
with respect to the $\mu$-th component $\hat{s}_{\mu}$ and  $\nu$-th component $\hat{s}_{\nu}$
, $\mathrm{Cov} \left( \hat{\mathbf{s}}, \hat{\varphi}_{\text{rel}}  \right)_{\mu}$ is the $\mu$-th component of the covariance vector with components $\mathrm{cov} \left( \hat{s}_{\mu}, \hat{\varphi}_{\text{rel}}  \right)$ and $\mathrm{Cov} \left( \hat{\mathbf{s}}  \right)_{\mu \nu}$ is the $\mu \nu$-th component of the covariance matrix of $\hat{\mathbf{s}}$ \footnote{The corresponding moments of the expansion are evaluated across an ensemble of identically obtained finite signal series. Hence, the underlying true signal and noise parameters remain constant.}.

The first term on the right hand side of Eq.~\eqref{eq:finite_bias_rule_dp_expansion} is the zeroth order of the expansion and thus the dominant contribution while the other terms represent small finite sample size corrections.
In the following we discuss these terms and review under which circumstances these corrections are relevant or can safely be neglected. 

The first correction involves the term $\left( \Delta \hat{\varphi}_{\text{rel}} \right)^2/2$ and is otherwise identical to the zeroth order term.
Nevertheless, the variance of the relative phase scales at least with $(\Delta \hat{\varphi}_{\text{rel}})^2 \sim \mathrm{SNR}_{\alpha}^{-2} / N_{\text{data}}$ and thus approaches zero quite fast.
The exact expression for the lower bound on the variance will be derived in terms of the Cramér-Rao bound in section~\ref{sec6}, but the term can be neglected in most cases. 

The second correction term involves the first derivative of $\hat{\gamma}$ and the covariances $\mathrm{cov} \left( \hat{\mathbf{s}}_{\mu},\hat{\varphi}_{\text{rel}} \right) $. Both depend on how the bias index and relative phase estimator change with the inverse signal-to noise ratios $\mathrm{SNR}_{\alpha}^{-1}$ and the estimated relative phase noise standard deviation $\hat{\sigma}_{\varphi_{\text{rel}}}$. 
For the statistical estimator of the relative phase the covariance term can be expanded into a power series of the moments of these quantities. 
To lowest order we obtain $\mathrm{cov} \left( \hat{\mathbf{s}}_{\mu},\hat{\varphi}_{\text{rel}} \right) \approx  \partial_{\mu} \hat{\varphi}_{\text{rel}} \left( \langle \hat{\mathbf{s}}_{\mu} \rangle \right) \mathrm{var}  \left( \hat{\mathbf{s}}_{\mu} \right)$. 
The term $\mathrm{var}  \left( \hat{\mathbf{s}}_{\mu} \right)$ effectively constitutes a variance of estimated noise standard deviations as the inverse signal-to-noise ratios are proportional to $\hat{\sigma}_{\alpha}$. 
For sufficiently large signal sample sizes the estimates of the noise standard deviations, e.g. obtained through a fit of the marginal densities as shown in Fig.~\ref{fig:overview_paper}d, on average will be much larger than the deviations, leading to $\left \langle \hat{\sigma}_{\alpha}\right \rangle^2 \gg \left \langle \hat{\sigma}_{\alpha}^2 \right \rangle / 2 $ and similarly $\left \langle \hat{\sigma}_{\varphi_{\text{rel}}}\right \rangle^2 \gg \left \langle \hat{\sigma}_{\varphi_{\text{rel}}}^2 \right \rangle / 2 $. 
As both derivative terms $\partial_{\mu} \hat{\varphi}_{\text{rel}} $ and $\partial_{\mu}\hat{\gamma}$ to lowest order are linear in $\hat{\mathbf{s}}$ the entire correction term scales approximately as $ \sin \left(\left\langle\hat{\varphi}_{\text{rel}} \right\rangle\right) \left \langle \hat{\mathbf{s}}\right\rangle^T  \left\langle \hat{\mathbf{s}} \right\rangle \mathrm{var}  \left( \hat{\mathbf{s}} \right)$. 
Under reasonable circumstances this correction therefore will be negligibly small.

The third correction term involves the Hessian of $\hat{\gamma}$ and the covariance matrix of $\hat{\mathbf{s}}$.
While the off-diagonal entries with $\mu \neq \nu$ of the covariance matrix $\mathrm{Cov} \left( \hat{\mathbf{s}}  \right)_{\mu \nu}$ vanish according to our first assumption of statistically independent noise terms the respective diagonal components with $\mu = \nu$ again effectively involve variances of estimated noise standard deviations. Correspondingly, the same argument as before can be applied to the diagonal entries of the covariance matrix. Since, the covariance matrix is diagonal, the contraction with the Hessian of $\hat{\gamma}$ is given by $\partial_{\mu}^2  \hat{\gamma} \left( \hat{\mathbf{s}} \right) \mathrm{var}  \left( \hat{\mathbf{s}} \right)_{\mu} $. Furthermore, as the absolute value of the second-order derivatives with respect to $\hat{s}_{\mu}$ is less than or equal to two, the entire correction term scales at most as $\sim  \cos \left(\left\langle\hat{\varphi}_{\text{rel}} \right\rangle\right) \mathrm{var}  \left( \hat{\mathbf{s}} \right)_{\mu} $. Consequently, one can also neglect the last second-order correction term in most cases. 

In summary, one can neglect any second and higher-order corrections for most practical purposes as long as $  N_{\text{data}} \gg \widehat{\mathrm{SNR}}_{\alpha}^{-2} $, $\left \langle \hat{\sigma}_{\varphi_{\text{rel}}}\right \rangle^2 \gg \left \langle \hat{\sigma}_{\varphi_{\text{rel}}}^2 \right \rangle / 2 $ and $\left \langle \hat{\sigma}_{\alpha}\right \rangle^2 \gg \left \langle \hat{\sigma}_{\alpha}^2 \right \rangle / 2 $ hold. 
In case of the zeroth-order estimator $\text{DSE}^{(0)}$ the gradient and Hessian of $\hat{\gamma}$ vanish entirely due to the constant bias index of $\hat{\gamma}=1$ leaving only the first correction term involving $\left( \Delta \hat{\varphi}_{\text{rel}} \right)^2$ which again is negligible small in most cases, too.

Finally, provided the correction terms in Eq.~\eqref{eq:finite_bias_rule_dp_expansion} can indeed be neglected, we arrive at the finite sample size version of the first rule of accuracy
\begin{align} \label{eq:final_finite_bias_rule_dp}
\hat{\gamma} \left(\left\langle \hat{\mathbf{s}} \right\rangle\right) \cos \left(\left\langle\hat{\varphi}_{\text{rel}} \right\rangle\right) \approx \gamma \cos \left(\varphi_{\text{rel}} \right).
\end{align}
This relation only differs from its asymptotic counterpart in Eq.~\eqref{eq:asymptotic_limit_bias_rule_dp} with regard to the evaluation at the expectation values of $\hat{\mathbf{s}}$ and $\hat{\varphi}_{\text{rel}}$.
Consequently, the estimated relative phase bias can also be well predicted for finite sample sizes principally allowing to correct the bias of the relative phase estimates if the true signal-to-noise ratios are known.

\subsection{Second rule of accuracy}

\subsubsection{Asymptotically large sample size}
In order to derive the second rule of accuracy, we start with the asymptotic relation of the variances, Eq.~\eqref{eq:signal_variance}, and calculate the product of two such variances under consideration of Eq.~\eqref{eq:xi_Def} which yields the relation
\begin{align}\label{eq:product:variances}
    \Delta X_{\Ri} \Delta X_{\Rii} = \frac{A_{\Ri} A_{\Rii}}{2\xi}   .
\end{align}

By applying the central assumption, Eq.~\eqref{eq:assumpt_unbiased_variance}, to Eq.~\eqref{eq:product:variances} and again dropping the expectation value due to the vanishing fluctuations in the limit of asymptotically large sample sizes, we obtain the second rule of accuracy
\begin{align}
\hat{\xi}^{-1} \hat{A}_{\Ri} \hat{A}_{\Rii}  &= \xi^{-1} A_{\Ri} A_{\Rii}.
\end{align} 
which relates the estimated and true amplitudes through the estimated and true signal-to-noise ratios.

In case that both output signals show the same contrast, the estimated amplitudes as well as the underlying true amplitudes coincide for both sensors.
Consequently, we obtain the relation
\begin{align}\label{eq:2nd:rule:equal:amplitudes}
\hat{A}= \left(\frac{\hat{\xi}}{\xi}\right)^\frac{1}{2} A.
\end{align}
Hence, in analogy to the first rule of accuracy the estimate of the amplitude will be positively biased if $\hat{\xi}>\xi$, see Fig.~\ref{fig:DSE_vs_algeb_vs_geo}b, and negatively biased if $\hat{\xi}<\xi$. 
However, since in this case the amplitudes are linearly connected with each other and independent of the relative phase, the amplitude bias is typically less severe than the relative phase bias determined by Eq.~\eqref{eq:rel:phase:bias:asymptotic}.

\subsubsection{Finite sample sizes}
For finite samples sizes we need to evaluate the expectation value on the left-hand side of Eq.~\eqref{eq:assumpt_unbiased_variance}. 
By inserting Eq.~\eqref{eq:signal_variance} into Eq.~\eqref{eq:assumpt_unbiased_variance} and introducing $\xi_\alpha = (1+ 2/ \mathrm{SNR}^2_{\alpha})^{-1/2} $ we obtain for each variance the relation
\begin{align} \label{eq:amplitute_rule_finite_start}
         \left\langle \left( \Delta x_{\alpha} \right)^2 \right\rangle = \left\langle \hat{\xi}_{\alpha}^{-1} \frac{\hat{A}_{\alpha}^2}{2}  \right\rangle .
\end{align}
Again an exact, closed form evaluation is not feasible and we therefore apply the second order multivariate delta method to obtain an approximate expression. 
Thus, we expand the expectation value, Eq.~\eqref{eq:amplitute_rule_finite_start}, around the mean estimated amplitude $\left\langle \hat{A}_{\alpha}  \right\rangle$ and the mean signal-to-noise ratio $\left\langle \hat{\mathscript{s}}_{\alpha} \right\rangle = \left\langle \widehat{\mathrm{SNR}}_{\alpha}\right\rangle$.
Finally, we obtain the relation
\begin{align}\label{eq:finite_2nd:rule:md_expansion}
      \left\langle \hat{\xi}_{\alpha}^{-1} \hat{A}_{\alpha}^2  \right\rangle &\approx \hat{\xi}_{\alpha}^{-1}  \left( \left\langle \hat{\mathscript{s}}_{\alpha} \right\rangle \right) \left\langle \hat{A}_{\alpha}  \right\rangle^2 \nonumber\\
       &+ \hat{\xi}_{\alpha}^{-1}  \left( \left\langle \hat{\mathscript{s}}_{\alpha} \right\rangle \right) \left( \Delta  \hat{A}_{\alpha} \right)^2 \nonumber  \\
     &+ 2\left\langle \hat{A}_{\alpha}  \right\rangle\partial_{\alpha} \hat{\xi}_{\alpha}^{-1}  \left( \left\langle \hat{\mathscript{s}}_{\alpha} \right\rangle \right)   \mathrm{cov} \left(  \widehat{\mathrm{SNR}}_{\alpha}, \hat{A}_{\alpha} \right) \nonumber \\
      &+ \frac{1}{2} \left\langle \hat{A}_{\alpha}  \right\rangle^2 \partial_{\alpha}^2 \hat{\xi}_{\alpha}^{-1}  \left( \left\langle \hat{\mathscript{s}}_{\alpha} \right\rangle \right) \left( \Delta  \widehat{\mathrm{SNR}}_{\alpha} \right)^2 ,
\end{align}
where $\partial_{\alpha} = \partial / \partial \hat{\mathscript{s}}_{\alpha} $ is the first-order partial derivative with respect to the signal-to-noise ratio $\widehat{\mathrm{SNR}}_{\alpha}$.
Similarly to the first rule of accuracy, the zeroth order of Eq.~\eqref{eq:finite_2nd:rule:md_expansion} provides the main contribution while the second order corrections in terms of the variance and covariance constitute finite sample size corrections.

The  first correction term involving the variance of the amplitude estimate $ \left( \Delta  \hat{A}_{\alpha} \right)^2$ is at least of the order of $\sigma^2_{\alpha} /  N_{\text{data}} $ according to its Cramér-Rao bound and yields the numerically largest correction to the constant order term compared to the other corrections.
For both other correction terms, we can find similar arguments as for the correction terms of the first rule meaning that under reasonable circumstances these terms are negligible. 

When dropping the negligible second-order terms in Eq.~\eqref{eq:finite_2nd:rule:md_expansion} and multiplying the expressions for signal $\Ri$ and $\Rii$, we eventually obtain 
\begin{align} \label{eq:2nd_rule_finite_final}
\hat{\xi}^{-1}  \left( \left\langle \mathbf{\hat{s}} \right\rangle \right) \left\langle \hat{A}_{\Ri}  \right\rangle  \left\langle \hat{A}_{\Rii}  \right\rangle \simeq \xi^{-1} A_{\Ri} A_{\Rii}.
\end{align}
This is the finite sample size version of the second rule of accuracy. 
Obviously, the bias indices govern the accuracy of the relative phase and the amplitude estimates at the same time. 
Again, we can construct an unbiased estimator for the signal amplitudes or correct previous estimates when the true bias index can be accurately estimated.

\section{Sensor calibration} \label{sec5}
In this section we show how the bias index can be extracted from a set of differential sensor data and subsequently use it to calibrate the sensor in order to correct and optimize the relative phase estimation. 
For this purpose we make use of the rules of accuracy introduced in the previous section. These rules relate the true and estimated values of relative phase and amplitude by means of the bias indices which depend on the assumed and actual noise parameter. 

The $\text{DSE}^{(0)}$, defined in Eqs.~\eqref{eq:signal_sample_ellipse_param_est}-\eqref{eq:signal_sample_rel_phase_est}, implicitly assumes $\hat{\gamma} = \hat{\xi} = 1$ and allows to directly estimate the relative phase $\hat{\varphi}_{\text{rel}}^{(0)}$ and amplitudes $\hat{A}_\alpha^{(0)}$ for a given data set. 
When additionally reliable estimates of the signal-to-noise ratio of the quantum sensor are obtainable, we can apply the rules of accuracy, Eqs.~\eqref{eq:asymptotic_limit_bias_rule_dp} and \eqref{eq:2nd:rule:equal:amplitudes}, to calibrate the sensor. The calibrated estimates for $\hat{\varphi}_{\text{rel}}^{c}$ and $\hat{A}_{\alpha}^{c}$ are obtained from the following relations
\begin{align} \label{eq:dp_bias_corr}
\hat{\varphi}_{\text{rel}}^{c}   =  \arccos \left( \frac{\cos \left(\hat{\varphi}_{\text{rel}}^{(0)} \right)}{\hat{\gamma}^c} \right)
\end{align}
and 
\begin{align} \label{eq:visib_bias_corr}
\hat{A}_{\alpha}^{c} = \left(\hat{\xi}^c\right)^{\frac{1}{2}} \hat{A}_{\alpha}^{(0)} ,
\end{align}
where we have replaced the true parameters in Eqs.~\eqref{eq:asymptotic_limit_bias_rule_dp} and \eqref{eq:2nd:rule:equal:amplitudes} with the calibrated ones.
The characteristic bias indices $\hat{\gamma}^c$ and $\hat{\xi}^c$ needed for the calibration can be extracted from the sensor data in different ways as we will show in the following subsections. 
It is important to emphasize that the characteristic bias index $\hat{\gamma}^c$ does not coincide with the estimators bias index $\hat{\gamma}$ which is equal to one for the zeroth order statistical estimators.
On the contrary, $\hat{\gamma}^c$ and $\hat{\xi}^c$ will in practice never be equal to one due to the noise in the recorded signals, see Eqs.~\eqref{eq:gamma_Def} and \eqref{eq:xi_Def}. 

The calibration technique presented in this section can in principle be combined with other estimation methods.
However, in our derivation we consider only the $\text{DSE}^{(0)}$ and apply its unique features to generate an efficient as well as easy-to-implement approach for calibrating differential quantum sensors.
For notational convenience, we therefore drop the upper index $(0)$ for the amplitude $\hat{A}_\alpha^{(0)}$ and relative phase $\hat{\varphi}_{\text{rel}}^{(0)}$ estimates for the remainder of this section.

\subsection{Distribution of relative phase estimates}
In real world applications the true noise variance and amplitudes are unknown and therefore naturally also the true bias index is unknown. 
However, when combining the data from several differential measurements to form a finite set of relative phase estimates $\left\lbrace \hat{\varphi}_{\text{rel},i} \right\rbrace_{i=1}^{m}$, we can infer the bias factor statistically by considering the distribution of the estimates $f \left( \hat{\varphi}_{\text{rel}}  ; \gamma, \boldsymbol{\hat{\gamma}} \right)$. 
Since, in general the estimators implicit signal-to-noise ratio does vary depending on the true relative phase the distribution of estimates is in principal characterized by $m+1$ different parameters \footnote{$m$ different bias indices $\hat{\gamma}_i$ and the true bias index.}.

A key advantage of the $\text{DSE}$  over other ellipse parameter estimation methods is the fact that it allows to set the estimators bias factor $ \hat{\gamma}_i$ for every relative phase estimate. 
In the special case of the $\text{DSE}^{(0)}$ all bias indices are already trivially specified as $\hat{\gamma}_i = 1$. 
Thus, the distribution of estimates from $\text{DSE}^{(0)}$ can be characterized by just one distributional parameter, namely the true bias index $\gamma$. 
This feature allows to significantly reduce the complexity of extracting a proper estimate of the true bias index.

Although we perform the following derivation for the specific case of $\text{DSE}^{(0)}$ the approach  works seamlessly for all other $\text{DSE}$ estimators. In regard to other ellipse parameter estimation methods the limiting factor are the unknown correction terms in the rules of accuracy requiring further method-specific adjustments to derive the distribution of relative phase estimates.

In the limit of asymptotically large $N_{\text{data}}$ the variance of the relative phase estimates vanishes. 
Consequently, the distribution of relative phase estimates only depends on the distribution of the underlying true relative phase values and the employed estimator. 
To derive the distribution, we start by solving the first rule of accuracy, Eq.~\eqref{eq:asymptotic_limit_bias_rule_dp}, for the relative phase estimate 
\begin{align} \label{eq:1strule_zero_order}
\hat{\varphi}_{\text{rel}} = \arccos \left( \gamma \cos \left( \varphi_{\text{rel}} \right) \right). 
\end{align}

\begin{figure}[t]
\centering
\includegraphics[width=\columnwidth]{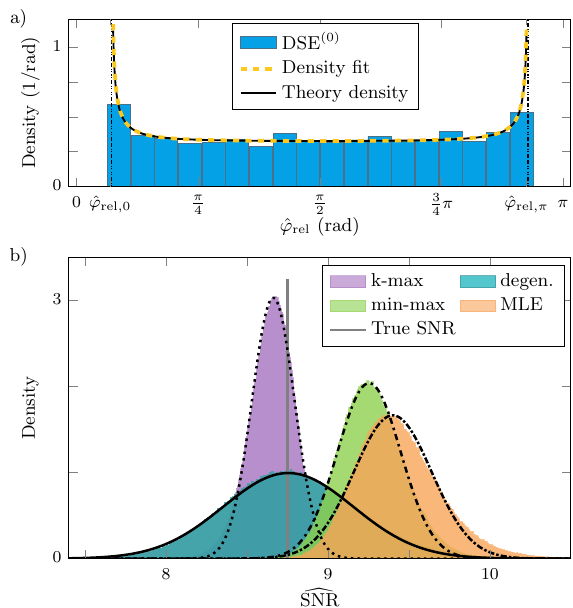}
    \caption{Extraction of the bias index and signal-to-noise ratio:
    (a) Representative histogram of relative phase estimates $\hat{\varphi}_{\text{rel}} $ (blue bars) generated from $10^3$ uniformly sampled true relative phase values between $0$ and $\pi$ using the $\text{DSE}^{(0)}$. Each data set contains $N_\mathrm{data}=100$ signal points with equal amplitudes $A_{\Ri}=A_{\Rii} = 0.35$, equal offsets $c_{\Ri}=c_{\Rii} = 0.5$ and offset noise standard deviation of $\sigma = 0.04$.
    Fitting the distribution function from Eq.~\eqref{eq:asympt_pdf} (dotted yellow line) to the histogram yields an estimated signal-to-noise-ratio of $\widehat{\mathrm{SNR}} = 8.72$ which closely matches the true value $\mathrm{SNR} = 8.75$ (solid black line).
    (b) Statistical distribution of extracted signal-to-noise ratios from an ensemble of similar data sets using either the maximum-likelihood estimator (orange), Eq.~\eqref{eq:MLE_gamma}, the degeneracy extraction  (turquoise), Eq.~\eqref{eq:gamma_est_degen}, the average of the smallest and largest observed correlation coefficient (light green), Eq.~\eqref{eq:gamma_est_min_max}, or the mean of the top 5 \% largest observed correlation coefficients (purple),  Eq.~\eqref{eq:gamma_est_k_max}. 
    The means and standard deviations of the distributions obtained from a Gaussian fit are given by $\widehat{\mathrm{SNR}} = 9.4 \pm 0.2$ (MLE, densely dash-dotted line), $\widehat{\mathrm{SNR}} = 8.8 \pm 0.4$ (degen., solid line), $\widehat{\mathrm{SNR}} = 8.7 \pm 0.1$ (k-max, dotted line), and $\widehat{\mathrm{SNR}} = 9.3 \pm 0.2$ (min-max, dash-dotted line), respectively.
    The results are based on $10^4$ synthetic signal data sets generated for 25 equally-spaced values of $\varphi_{\text{rel}}$ each with sample size $N_\mathrm{data}=250$, equal amplitudes $A_{\Ri}=A_{\Rii} = 0.35$, equal offsets $c_{\Ri}=c_{\Rii} = 0.5$ and offset noise standard deviation of $\sigma = 0.04$.
    }
    \label{fig:Hist_phi_rel_Hist_gamma}
\end{figure}

Next, we consider the simplified yet practical case, 
where the underlying true relative phase values $\varphi_{\text{rel}}$ are sampled from a uniform distribution $g \left(\varphi_{\text{rel}}  \right) = 1 / \pi$ with support $\left[0, \pi \right)$. By applying the change of variable technique for functions of random variables we obtain the distribution of relative phase estimates 
\begin{align} \label{eq:asympt_pdf}
f \left( \hat{\varphi}_{\text{rel}}  ; \gamma \right)  &= \abs{\frac{\mathrm{d} \varphi_{\text{rel}}}{\mathrm{d} \hat{\varphi}_{\text{rel}}}} \, g \left(\varphi_{\text{rel}}\right) \nonumber \\
&= \frac{ \sin \left(\hat{\varphi}_{\text{rel}} \right) }{ \pi \sqrt{\gamma^2 - \cos^2 \left(\hat{\varphi}_{\text{rel}}\right)}}.  
\end{align} 
This distribution is bimodal with peaks at the degeneracy estimates $\hat{\varphi}_{\text{rel},0} = \arccos \left(\gamma \right)$ and $\hat{\varphi}_{\text{rel},\pi} = \pi - \hat{\varphi}_{\text{rel,0}}$ while being approximately uniform in between, see Fig.~\ref{fig:Hist_phi_rel_Hist_gamma}. 
Apparently, the position of the peaks corresponds to the bias at a true relative phase of $\varphi_{\text{rel}} = 0$ or $\pi$, respectively, and 
bounds the support $[\hat{\varphi}_{\text{rel,0}}, \, \hat{\varphi}_{\text{rel},\pi}]$.

Formally, the distribution, Eq.~\eqref{eq:asympt_pdf}, is resemblant of an arcsine distribution which is rooted in the fact that the associated correlation coefficient $\hat{\rho}= \cos \left(\hat{\varphi}_{\text{rel}}\right)$ actually follows an arcsine distribution  $\hat{\rho} \sim \operatorname{Arcsine} \left(-\gamma, \gamma \right)$ with support $\left[-\gamma, \gamma \right]$.

In practice, only a finite number of relative phase estimates $m$ will be available from sensor measurements, where each phase estimate is obtained from a finite number of $N_{\text{data}}$ signal points.
The number of relative phase estimates $m$ therefore determines how well the distribution, Eq.~\eqref{eq:asympt_pdf}, is sampled.
In addition, the signal sample size $N_{\text{data}}$ of each estimate influences the variance of relative phase estimates. 
In contrast to the idealized case of asymptotically large sample size $N_{\text{data}}$ considered so far the non-vanishing variance of the $m$ estimates will thus induce a broadening of the former infinite peaks around $\hat{\varphi}_{\text{rel,0}}$ and $\hat{\varphi}_{\text{rel},\pi}$. 
 
As a consequence, the actual probability density function of $\hat{\varphi}_{\text{rel}}$ is a convolution of the originally derived density function $ f \left(\hat{\varphi}_{\text{rel}}; \gamma \right) $ with the fluctuation density $p \left( \delta \hat{\varphi}_{\text{rel}}; \boldsymbol{\theta}_{\delta \hat{\varphi}_{\text{rel}}} \right) $ which is characterized by $\boldsymbol{\theta}_{\delta \hat{\varphi}_{\text{rel}}}$. The actual density therefore is given by the following convolution integral  
\begin{align} \label{eq:convolved_density}
\mathcal{F} \left( \left\langle \hat{\varphi}_{\text{rel}} \right\rangle; \gamma, \boldsymbol{\theta}_{\delta \hat{\varphi}_{\text{rel}}} \right) = \int_{\mathbb{R}} \mathrm{d} \hat{\varphi}_{\text{rel}} \, f \left(\left\langle \hat{\varphi}_{\text{rel}} \right\rangle; \gamma \right) p \left( \delta \hat{\varphi}_{\text{rel}}; \boldsymbol{\theta}_{\delta \hat{\varphi}_{\text{rel}}}  \right).
\end{align}
Due to the fluctuations of relative phase estimates the convolved density depends on the mean $\lbrace \left\langle \hat{\varphi}_{\text{rel}} \right\rangle \rbrace_{i=1}^m$ instead of the perfectly precise relative phase estimate assumed in the original density, Eq.~\eqref{eq:asympt_pdf}.  

In general the integral in Eq.~\eqref{eq:convolved_density} cannot be solved analytically in a closed form. 
Even in case of Gaussian fluctuations, which according to the distribution of the residuals in Fig.~\ref{fig:first_rule_of_accuracy}c are a plausible assumption, the convolution integral has to be solved numerically.
This process however is quite cumbersome, as the variance of the relative phase estimates does change considerably with the underlying true relative phase value particularly close to the degeneracies.
In addition, one needs sufficiently many estimates $m$ to properly resolve the full width of the two peaks.

Although probability density fits using the original density can yield reasonable estimates for the bias index, see Fig.~\ref{fig:Hist_phi_rel_Hist_gamma}a, it is not self evident to choose appropriate values for the number of bins, the suitable solver, as well as other parameters and settings of the numerical optimization.
Therefore, we disregard the density-fit approach for the remainder of this article and present more robust approaches to obtain the bias index in the next subsection.

\subsection{Practical bias index estimation techniques}
A well established technique to obtain reliable estimates of distribution parameters is maximum-likelihood estimation (MLE).
Since the distribution of observed correlation coefficients in the asymptotically large limit $(N_{\text{data}} \rightarrow \infty)$ is solely characterized by the true bias index $\gamma$ the MLE for this parameter is given by
\begin{align} \label{eq:MLE_gamma}
\hat{\gamma}^c_{\text{MLE}} &= \underset{i=1,...,m}{\max} \left\lbrace \abs{\cos \left( \hat{\varphi}_{\text{rel},i} \right) } \right\rbrace .
\end{align}
Consequently, the closer some of the underlying true relative phase values are to the degeneracies the more accurate the estimation $\hat{\gamma}^c_{\text{MLE}}$ will be. 
Obviously, it is easier to find such phase values if the total number of phase estimates $m$ is not too small.
Moreover, the MLE of the bias index can still be applied in case of finite sample sizes $N_{\text{data}}$ even though it originally assumes vanishing relative phase variances.
Clearly, the larger the considered signal sample sizes $N_{\text{data}}$ are, the more accurate the estimates of the bias index will be due to the inverse scaling with $N_{\text{data}}$ of the variance of relative phase estimates.
Nevertheless, as we will show in the next subsection, the MLE is always a solid option to estimate the bias index.

Aside from the MLE another potent strategy is to estimate the true bias index by directly targeting the degeneracies in a calibration measurement. 
This approach requires tunability of the setup such that the relative phase values at $\varphi_{\text{rel}} =0$ or $\pi$ can be explicitly measured. 
For differential atom interferometers e.g., this can be achieved by adjusting the pulse separation time $T$.
Accordingly, we define the degeneracy estimator of the bias index as
\begin{align} \label{eq:gamma_est_degen}
    \hat{\gamma}^c_{0} = \cos \left( \hat{\varphi}_{\text{rel,0}} \right),
\end{align}
where $\hat{\varphi}_{\text{rel,0}}$ is the relative phase estimate at ${\varphi}_{\text{rel}}=0$.
Equivalently, the second degeneracy point at $\pi$ can be used to define the estimator $ \hat{\gamma}^c_{\pi} = \abs{\cos \left( \hat{\varphi}_{\text{rel,$\pi$}} \right)}$.  
Since the estimator is independent of the number of estimates $m$ the estimation error of $\hat{\gamma}^c$ will solely depend on the signal sample size $N_{\text{data}}$ rendering this in principle the most resource-efficient approach.

For small signal sample sizes and substantial detection noise, the likelihood increases that some relative phase estimates will be smaller or larger than the expected estimates at the degeneracies $\hat{\varphi}_{\text{rel},0}$ and $\hat{\varphi}_{\text{rel},\pi}$.
As a result the bias index estimates from the MLE, Eq.~\ref{eq:MLE_gamma}, and the targeted approach at the degeneracies, Eq.~\ref{eq:gamma_est_degen}, can be overestimated reducing the effectiveness of the calibration. 
To bypass this pitfall we find the following adjusted estimators for the bias index to be useful. 
First, instead of solely considering the absolutely largest observed correlation coefficient as with the MLE one can average the magnitudes of the smallest and largest observed correlation coefficients to obtain the estimate
\begin{align} \label{eq:gamma_est_min_max}
    \hat{\gamma}^c_{\text{mm}} = \langle \lvert  \underset{i=1,...,m}{\min} \left\lbrace \cos \left( \hat{\varphi}_{\text{rel},i} \right)  \right\rbrace \rvert  , \lvert \underset{i=1,...,m}{\max} \left\lbrace \cos \left( \hat{\varphi}_{\text{rel},i} \right)  \right\rbrace \rvert  \rangle.
\end{align}
In case either the minimum or maximum correlation coefficient differs significantly from the asymptotically expected value due to finite sample fluctuations, the proposed "min-max" scheme defined in Eq.~\eqref{eq:gamma_est_min_max} slightly reduces the inaccuracy in the estimated bias index. 

This approach can be further generalized to average over the $k$ largest magnitudes of observed correlation coefficients leading to the estimate
\begin{align} \label{eq:gamma_est_k_max}
\hat{\gamma}^c_{\text{kmax}} = \langle \underset{i=1,...,m}{\operatorname{k-max}} \left\lbrace \lvert  \cos \left( \hat{\varphi}_{\text{rel},i} \right) \rvert \right\rbrace   \rangle .
\end{align}
It is convenient to choose $k$ as a fraction of the total number of estimates $k=\lfloor m\,  p\rfloor$, where $p$ typically is only a few percent.
This approach can deliver very accurate and precise estimates of the bias index, in particular for dedicated campaigns with a large number of total phase estimates.

\subsection{Calibration results}
With these estimators of the bias index at hand, we can now calibrate the extracted signal parameter by applying Eq.~\eqref{eq:dp_bias_corr} and \eqref{eq:visib_bias_corr}. 
The calibration goodness is evaluated in terms of resulting relative phase and amplitude bias, which is compared to the established methods from Fig.~\ref{fig:DSE_vs_algeb_vs_geo} considering synthetic data. 
In contrast to the previous prescribed scan of the true relative phase value in equidistant steps we now consider a different benchmark scenario.

\begin{figure}[t]
\centering
\includegraphics[width=\columnwidth]{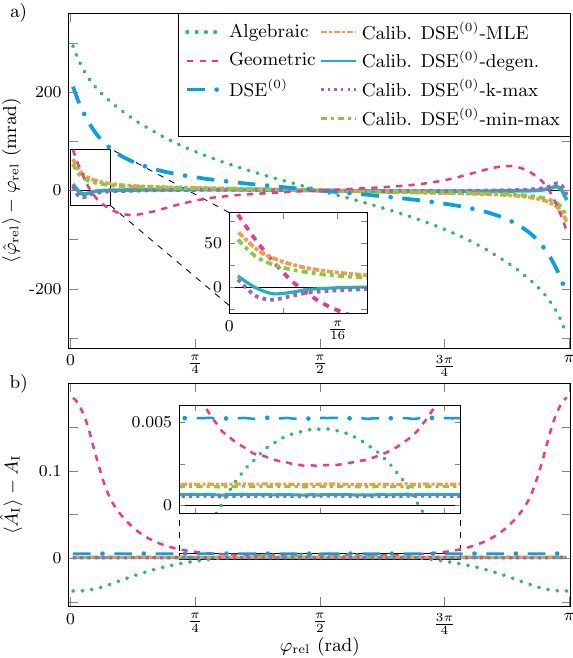}
    \caption{
     Bias correction through sensor calibration:
     (a) Mean relative phase bias $\langle \hat{\varphi}_{\text{rel}} \rangle - \varphi_{\text{rel}}$ as a function of the true relative phase $\varphi_{\text{rel}}$ for the calibrated $\text{DSE}^{(0)}$, Eq.~\eqref{eq:dp_bias_corr}, compared with the uncalibrated $\text{DSE}^{(0)}$ (dash-dotted blue line) as well as the algebraic (dotted green line) and geometric (dashed red line) methods.
     The calibration was performed for all four bias index extraction methods presented in Fig.~\ref{fig:Hist_phi_rel_Hist_gamma} (same color code) and drastically reduces the bias in all cases showing an optimal performance over the full range of relative phase values.
     (b) Similar comparison for the bias of the signal amplitude $\langle \hat{A}_{\Ri} \rangle - A_\Ri$ resulting in an effectively complete correction of the already small amplitude bias. 
     The results are based on $10^4$ synthetic signal data sets for each of the 400 uniformly sampled true relative phase values between $0$ and $\pi$ and were generated with sample size $N_\mathrm{data}=250$, equal amplitudes $A_{\Ri}=A_{\Rii} = 0.35$, equal offsets $c_{\Ri}=c_{\Rii} = 0.5$ and offset noise standard deviation of $\sigma = 0.04$. 
     The mean estimates are obtained from the bin average in each of the 100 bins. }
    \label{fig:sensor_calibration}
\end{figure}

We randomly sample the $m$ underlying true relative phase values in every campaign from a uniform distribution with support $\left[0, \pi \right]$. For each of the $m$ true relative phase values we then generate $N_{\text{data}}$ signal points with unique noise realization obtained from the same noise distribution. Finally, we calculate the common statistical measures like mean, variance and bias over all campaigns.
This approach introduces more randomness and is supposed to mimic real world imperfections e.g. difficult to control offset phases and other uncertainties.
Consequently, the bias indices extracted from every campaign fluctuate accordingly.

In Fig.~\ref{fig:Hist_phi_rel_Hist_gamma}b the corresponding distributions of signal-to-noise ratios obtained from one million simulated campaigns each with $m=400$ and $N_{\text{data}} = 250$ are visualized for the bias index estimators defined in Eqs.~\eqref{eq:MLE_gamma} to \eqref{eq:gamma_est_k_max}. 
The true signal-to-noise ratio for this comparison was set to $\text{SNR} = 8.75$.
Hence, the horizontal displacement between the distribution of each tested estimator shown in Fig.~\ref{fig:Hist_phi_rel_Hist_gamma}b and the true value reflects the estimators bias, while the distributions width corresponds to its standard deviation. Both bias and variance of the estimator ultimately impact the goodness of the calibration.

In Fig.~\ref{fig:sensor_calibration} we evaluate the calibration goodness of the bias index estimators $ \hat{\gamma}^c_{\text{MLE}}, \hat{\gamma}^c_{0},\hat{\gamma}^c_{\text{mm}}$ and $\hat{\gamma}^c_{\text{kmax}}$ across $10^4$ campaigns consisting again of $m=400$ estimates each obtained from $N_{\text{data}} = 250$ by analyzing the relative phase bias and amplitude bias.
In comparison to the algebraic and geometric method as well as the uncalibrated DSE, our calibration technique substantially reduces the bias both for the relative phase and amplitude regardless of the employed bias index estimator. 
Most notably, the calibration provides an extended sensitivity window as $\partial \hat{\varphi}_{\text{rel}} / \partial \varphi_{\text{rel}}  \approx 1$ almost until the degeneracies, which is unmatched by the conventional methods. 

In addition, the amplitude calibration is perfectly steady and almost unbiased over the entire domain of true relative phase values. 
This includes the degeneracies, where conventional methods without further constraints can yield nonphysical amplitude estimates \cite{fowler2026practical}.

As a result, we have demonstrated that in principle even highly noisy differential quantum sensors can be properly calibrated. 
Any small inaccuracies in the calibrated results near the degeneracies can be mitigated by considering higher volumes of total data points in a calibration campaign. 
So in theory there is no fundamental limit to achieve perfect accuracy for asymptotically large data sets even when the quantum noise floor is reached. 
In the next subsection we analyze the error scaling of the considered bias index estimators in several regimes of the $(m, N_{\text{data}})$ parameter space.

\subsection{Error analysis of bias index estimators}
In order to evaluate the accuracy and precision of each discussed estimator $\hat{\gamma}^c$ of the true bias index we consider the relative error of the implicit $\widehat{\mathrm{SNR}}^c$ 
\begin{align}\label{eq:}
    \mathcal{E}\left( \widehat{\mathrm{SNR}}^c \right) = \frac{\mathrm{RMSE} \left( \widehat{\mathrm{SNR}}^c \right)}{\mathrm{SNR}},
\end{align}
where $\mathrm{RMSE} \left( \widehat{\mathrm{SNR}}^c \right) $ is the square root of the quadrature sum of bias and standard deviation of $\widehat{\mathrm{SNR}}^c$.
In general, there are two dimensions that impact the relative error: the signal sample size $N_{\text{data}}$ and the number of signal series $m$.
For a given resource budget of total signal points $N_{\text{tot}} = m N_{\text{data}} $ one naturally wants to find the optimal allocation of $N_{\text{data}} $ and $m$ to minimize the relative error in the estimated bias index.

\begin{figure}[t]
\centering\includegraphics[width=\columnwidth]{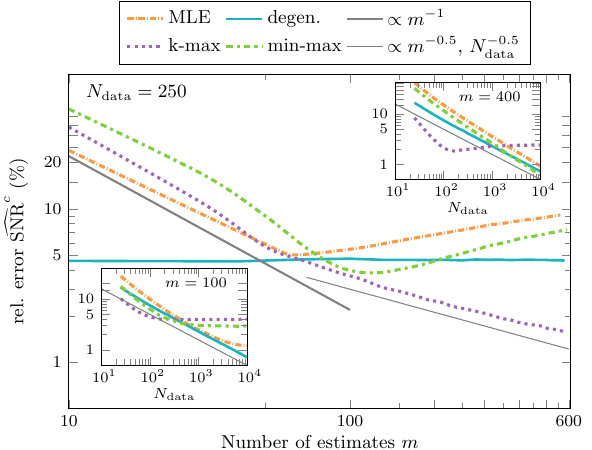}
    \caption{
    Relative root-mean-square error of the extracted signal-to-noise ratios $\widehat{\mathrm{SNR}}^c$ for all four bias index extraction methods applied in Figs.~\ref{fig:Hist_phi_rel_Hist_gamma} and \ref{fig:sensor_calibration} (same color code) as a function of the number of randomly sampled relative phase estimates $m$ for a constant signal sample size $N_\mathrm{data}=250$. 
    The insets show the scaling of the relative error for varying signal sample size $N_\mathrm{data}$ and a constant number of signal series $m=100$ and $400$, respectively.  
    The gray lines show typical scaling behaviors in $m$ and $N_\mathrm{data}$ that can be reached for some of the extraction methods.
    }
    \label{fig:rel_error_snr}
\end{figure}

A convergence analysis for the estimators $\hat{\gamma}^c_{\text{MLE}}, \hat{\gamma}^c_{0},\hat{\gamma}^c_{\text{mm}}$ and $\hat{\gamma}^c_{\text{kmax}}$, defined in Eqs.~\eqref{eq:MLE_gamma} to \eqref{eq:gamma_est_k_max}, is shown in Fig.~\ref{fig:rel_error_snr}. 
Here, we compare the performance of the estimators across four principal regimes of the $(m, N_{\text{data}})$ parameter space. 
In the small-$m$, small-$N_{\text{data}}$ regime as well as the large-$m$, small-$N_{\text{data}}$ regime the k-max method clearly outperforms the other three methods regarding the relative error in the extracted signal-to-noise ratio. For small-$m$, large-$N_{\text{data}}$ the degeneracy extraction as well as the MLE method are generally favorable with the degeneracy extraction method being the first choice if applicable. Finally, in the large-$m$, large-$N_{\text{data}}$ regime, all methods despite k-max exhibit similar convergence behavior with the min-max method being slightly ahead at very large $N_{\text{data}}$.

By comparing results for different noise levels, we find that the amount of noise can impact the performance of the individual estimators and has to be taken into account as well.
Across different noise regimes the MLE seems to provide the most reliable and robust results and should therefore be considered first.
As a rule of thumb when using the MLE one should choose $N_{\text{data}} \gg m$ for a calibration campaign to minimize the relative error efficiently.

\section{Fundamental limits of precision and accuracy} \label{sec6}
In this section we investigate the fundamental precision limits in differential sensing when technical noise is dominant compared to the quantum noise floor. 
While the quantum projection noise (QPN) imposes the standard quantum limit, bounding the achievable precision to $\left( \Delta {\hat{\theta}} \right)^2 \geq m^{-1} N^{-1}$, the ultimate theoretical boundary is the Heisenberg limit allowing for precision bounds of up to $\left( \Delta {\hat{\theta}} \right)^2 \geq m^{-1} N^{-2}$ \cite{yurke19862,oblak2005quantum}, where $N$ is the number of particles. 
These bounds are central to experimentalists and engineers alike as they provide a fundamental benchmark and further allow to efficiently allocate resources to optimize the sensor precision  \cite{demkowicz2015quantum}.

In field-deployable settings the total noise variance 
\begin{align}
    \sigma_{\text{tot}}^2 = \sigma_{\text{tech}}^2 + \sigma_{\text{quant}}^2
\end{align}
given by the sum of technical noise variance $\sigma_{\text{tech}}^2$ and quantum noise variance $\sigma_{\text{quant}}^2$ is often dominated by technical noise and the quantum limits are hard to reach.
Therefore, it is essential to obtain similar precision bounds based on the technical noise.

In the following subsections, we investigate such precision bounds by deriving the Cramér-Raó bound (CRB) for the variances and covariances of the signal parameters under technical noise, in particular for offset and amplitude noise. 
We start with the idealized case of an unbiased estimator, before we take into account the rules of accuracy for the relative phase and amplitudes to provide the adjusted CRB for biased estimators. We conclude this section by evaluating the calibration efficiency using the CRB and rules of accuracy and show the origin of the well-known scaling laws of bias and variance with the noise variances.

\subsection{Cramér-Rao bound for unbiased estimators}
The CRB constitutes a fundamental lower bound on the covariance matrix $ \boldsymbol{\Sigma}_{\boldsymbol{\hat{\theta}}}$ of an estimator $\boldsymbol{\hat{\theta}}$ based on the Fisher information matrix (FIM) $\mathcal{I}  \left(\boldsymbol{\theta} \right)$ \cite{kay1993statistical},\footnote{Mathematically, this requires certain weak regularity conditions: The likelihood function has infinite support, is at least one time continuously differentiable, and the expected value of the estimator $\boldsymbol{\hat{\theta}}$ converges uniformly for all underlying $\boldsymbol{\theta}$ }.
In case of an unbiased estimator the CRB is defined as 
\begin{align} \label{eq:CRB_def}
    \boldsymbol{\Sigma}_{\boldsymbol{\hat{\theta}}} \geq \mathcal{I}^{-1}  \left(\boldsymbol{\theta} \right) .
\end{align}
The FIM $\mathcal{I} \left(\boldsymbol{\theta} \right)$ of the parameter vector $\boldsymbol{\theta} = \left( c_{\Ri}, c_{\Rii}, A_{\Ri}, A_{\Rii}, \phi, \varphi_{\text{rel}} \right)^T$ is a $6\times 6$ matrix and corresponds to the sum over the Fisher information of every signal data point.
Hence, each component of the FIM can be obtained from
\begin{align} \label{eq:FIM_sum}
    \mathcal{I}_{k,\ell} = \sum_{i=1}^{ N_{\text{data}} } \eval{I_{k,\ell} }_{\phi=\phi_i} ,
\end{align}
where $k,\ell=1,...,6$ and $\phi_i$ is the phase of the individual data point $i$.
The individual components of the Fisher information are determined by the relation
\begin{align}
    I_{k,\ell}  &=  {\frac {\partial {\boldsymbol {X}_{0}}^{T}}{\partial \theta _{k}}}{\mathrm{Cov}^{-1} \left(\boldsymbol {\varepsilon} \right)}{\frac {\partial {\boldsymbol {X }_{0}}}{\partial \theta _{\ell}}} \nonumber \\
    &+{\frac {1}{2}}\operatorname {tr} \left({\mathrm{Cov}^{-1} \left(\boldsymbol {\varepsilon} \right)}{\frac {\partial\mathrm{Cov} \left(\boldsymbol {\varepsilon} \right)}{\partial \theta _{k}}}{\mathrm{Cov}^{-1} \left(\boldsymbol {\varepsilon} \right)}{\frac {\partial \mathrm{Cov} \left(\boldsymbol {\varepsilon} \right)}{\partial \theta _{\ell}}}\right) ,
\end{align}
where $ \boldsymbol {X} \left( \phi  \right) = \boldsymbol {X}_{0} \left( \phi  \right) + \boldsymbol {\varepsilon}\left( \phi  \right)$ is the vector of the parametric signal model defined in Eq.~\eqref{eq:param_ellipse_model} composed of the noise free signal part $\boldsymbol {X}_{0} \left( \phi  \right)$ and the noise vector $\boldsymbol {\varepsilon}$ with covariance matrix $\mathrm{Cov} \left(\boldsymbol {\varepsilon} \right)$.
The vector representation of the noise free signal is given by
\begin{align}
   \boldsymbol {X}_{0} \left( \phi  \right) &= \begin{pmatrix}
        c_{\Ri} + A_{\Ri} \cos \left( \phi \right) \\
c_{\Rii} + A_{\Rii} \cos \left( \phi + \varphi_{\text{rel}}\right) 
    \end{pmatrix} 
\end{align}
while the noise vector 
\begin{align}
    \boldsymbol {\varepsilon}\left( \phi  \right) = \begin{pmatrix}
        \epsilon_{c_{\Ri}}  + \epsilon_{A_{\Ri}}  \cos \left( \phi \right) \\
        \epsilon_{c_{\Rii}}  + \epsilon_{A_{\Rii}}  \cos \left( \phi  + \varphi_{\text{rel}} \right)
    \end{pmatrix} 
\end{align}
contains the Gaussian offset $ \epsilon_{c_{\alpha}}$ and amplitude $ \epsilon_{A_{\alpha}}$ noise added to the signals.
Note, during this calculation we assume proper common-mode phase noise suppression resulting in vanishing relative phase noise $\epsilon_{\varphi_{\text{rel}}}$. 

If the phase is sampled uniformly and with sufficiently large sample size $N_{\text{data}}$, we can approximate the sum over all phases $\phi_i$ in Eq.\eqref{eq:FIM_sum} by an integral over the phase $\phi$ from $0$ to $2\pi$.
After integration we invert the FIM and obtain the CRBs for the variances of unbiased estimators of $\boldsymbol{\theta}$. 
The detailed derivation can be found in Appendix~\ref{Appendix_CRB_unbiased}.

As a result, the variance of offset estimates is bounded by
\begin{align}
 \operatorname{CRB}_0 \left[ \hat{c}_{\alpha} \right] &= \frac{\sigma_{c_{\alpha}} \sqrt{ \sigma_{c_{\alpha}}^2 +  \sigma_{A_{\alpha}}^2}}{N_{\text{data}}} \nonumber \\
    &\approx  \frac{\sigma_{c_{\alpha}}^2}{N_{\text{data}}} +   \frac{\sigma_{A_{\alpha}}^2}{2N_{\text{data}}} + \mathcal{O} \left( \sigma_{A_{\alpha}}^4 \right)
    \end{align}
  which is consistent with the standard errors for the mean under additive Gaussian noise in statistics. 
Further, the variance of signal amplitudes is bounded by
\begin{align} 
 \operatorname{CRB}_0 \left[ \hat{A}_{\alpha} \right] &=\frac{\sigma_{A_{\alpha}}^2}{N_{\text{data}}} \frac{ \sqrt{\sigma_{c_{\alpha}}^2 + \sigma_{A_{\alpha}}^2}}{ \sqrt{\sigma_{c_{\alpha}}^2 + \sigma_{A_{\alpha}}^2} -  \sigma_{c_{\alpha}} } \nonumber  \\
&\approx \frac{2 \sigma_{c_{\alpha}}^2 }{N_{\text{data}}} + \frac{3\sigma_{A_{\alpha}}^2}{N_{\text{data}}} + \mathcal{O} \left( \sigma_{A_{\alpha}}^4 \right) .
\end{align}
The variance of the relative phase meanwhile is bounded by         
\begin{align} 
 \operatorname{CRB}_0 \left[ \hat{\varphi}_{\text{rel}} \right]  &= \frac{2 \pi}{N_{\text{data}}} \left( \frac{1}{Q_{\Ri}} +  \frac{1}{Q_{\Rii}} \right) \nonumber  \\
 & \approx \frac{\sigma_{c_{\Ri}}^2 + \sigma_{A_{\Ri}}^2 + \sigma_{c_{\Ri}} \sqrt{\sigma_{c_{\Ri}}^2 + \sigma_{A_{\Ri}}^2 }}{N_{\text{data}} A_{\Ri}^2} \nonumber  \\
 &+\frac{\sigma_{c_{\Rii}}^2 + \sigma_{A_{\Rii}}^2 + \sigma_{c_{\Rii}} \sqrt{\sigma_{c_{\Rii}}^2 + \sigma_{A_{\Rii}}^2}}{N_{\text{data}} A_{\Rii}^2}  \nonumber \\
 &+ \mathcal{O} \left( \sigma_{c_{\alpha}}^4 , \sigma_{c_{\alpha}}^2 \sigma_{A_{\alpha}}^2 \sigma_{A_{\alpha}}^4 \right) ,\label{eq:CRB_DP_unbia}
\end{align}
where
\begin{align}
    Q_{\alpha} &= {A_{\alpha}}^2 \frac{2 \pi}{\sigma_{A_{\alpha}}^2 } \left(\sqrt{1+ \frac{\sigma_{A_{\alpha}}^2 }{\sigma_{c_{\alpha}}^2}} -1 \right)  \nonumber \\
    &+  \frac{2\pi \sigma_{c_{\alpha}}^3 (\sqrt{\sigma_{c_{\alpha}}^2+\sigma_{A_{\alpha}}^2} - \sigma_{c_{\alpha}})^2}{\sigma_{A_{\alpha}}^4 \sqrt{\sigma_{c_{\alpha}}^2+\sigma_{A_{\alpha}}^2}}. 
\end{align}
Similar to the rules of accuracy also the precision of the relative phase is effectively governed by the signal-to-noise ratios.

\subsection{Cramér-Rao bound for biased estimators}
In the more general case that the estimator $\boldsymbol{\hat{\theta}}$ of $\boldsymbol{\theta}$ is biased the CRB on the estimators covariance matrix is obtained by a congruence transformation of the unbiased CRB
\begin{align} \label{eq:def_biased_CRB}
    \boldsymbol{\Sigma}_{\boldsymbol{\hat{\theta}}} \geq  \boldsymbol{\chi} \left( \boldsymbol{\theta} \right) \mathcal{I}^{-1} \left( \bm{\theta}\right) \boldsymbol{\chi} \left( \boldsymbol{\theta} \right)^T ,
\end{align}
where $\boldsymbol{\chi} \left( \boldsymbol{\theta} \right) $ is the Jacobian of the expectation vector $\left\langle \boldsymbol{\hat{\theta}} \right\rangle$ with entries $\chi_{k, \ell} = \partial_{\theta_{\ell}}  \left\langle \hat{\theta}_k \right\rangle$. 

For the $\text{DSE}^{(0)}$ the expectation values for the relative phase and amplitude are given by the rules of accuracy, Eqs.~\eqref{eq:finite_limit_bias_rule_dp} and \eqref{eq:2nd_rule_finite_final}, while the expectation values of the offsets are unbiased. 
Therefore, the Jacobi matrix $\boldsymbol{\chi} \left( \boldsymbol{\theta} \right)$ and consequently the entire CRB, Eq.~\eqref{eq:def_biased_CRB}, can be calculated analytically for the $\text{DSE}^{(0)}$, see Appendix \ref{appendix_CRB_biased}.
The CRB of the  relative phase obtained in this case is thus given by
\begin{align}  \label{eq:biased_CRB}
\operatorname{CRB} \left[ \hat{\varphi}_{\text{rel}}  \right]  &=  \frac{4\operatorname{CRB}_0 \left[ \hat{A}_{\Ri} \right]}{\mathrm{SNR}_{\Ri}^2 \left( 2+ \mathrm{SNR}_{\Ri}^2 \right)} \frac{ \gamma^2  \cos^2 \left( \varphi_{\text{rel}} \right)}{\hat{\gamma}^2 - \gamma^2 \cos^2 \left( \varphi_{\text{rel}} \right) } \nonumber  \\
  &+ \frac{4\operatorname{CRB}_0 \left[ \hat{A}_{\Rii} \right]}{\mathrm{SNR}_{\Rii}^2 \left( 2+ \mathrm{SNR}_{\Rii}^2 \right)}  \frac{ \gamma^2  \cos^2 \left( \varphi_{\text{rel}} \right)}{\hat{\gamma}^2 - \gamma^2 \cos^2 \left( \varphi_{\text{rel}} \right) }  \nonumber  \\
  &+ \operatorname{CRB}_0 \left[ \hat{\varphi}_{\text{rel}}  \right]  \frac{\gamma^2  \sin^2 \left( \varphi_{\text{rel}} \right)}{\hat{\gamma}^2 - \gamma^2 \cos^2 \left( \varphi_{\text{rel}} \right)} .
\end{align}
Again, the precision of the relative phase is determined by the signal-to-noise ratios.

\begin{figure}
\begin{center}
\includegraphics[width=0.45\textwidth]{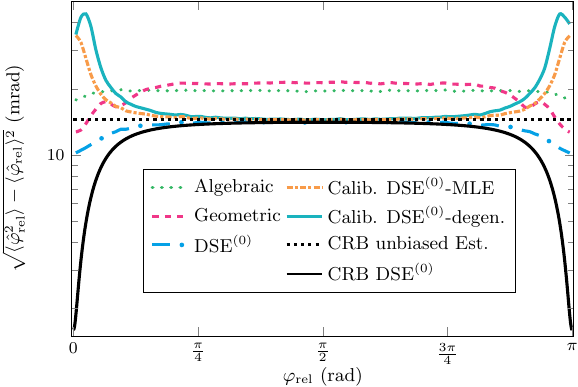}
 \end{center}
    \caption{
    Precision limits in relative phase retrieval.
    Standard deviation of the relative phase as a function of the true relative phase for the calibrated $\text{DSE}^{(0)}$ compared with the uncalibrated $\text{DSE}^{(0)}$ (dash-dotted blue line) as well as the algebraic (dotted green line) and geometric (dashed red line) methods.
    The calibration was performed for the maximum-likelihood estimator (dashed dotted orange line), Eq.~\eqref{eq:MLE_gamma} and the degeneracy extraction (turquoise solid line), Eq.~\eqref{eq:gamma_est_degen}.
    Biased estimators can yield precisions below the Cramér-Raó bound (CRB) of an unbiased estimator (dotted black line), Eq.~\eqref{eq:CRB_DP_unbia}, but cannot surpass their specific bias-adjusted CRB (solid black line for $\text{DSE}^{(0)}$, Eq.~\eqref{eq:biased_CRB}).  
    The data sets and parameters used in this Figure are identical to those of Fig.~\ref{fig:sensor_calibration}.
    }
    \label{fig:variance_phi_rel}
\end{figure}

As can be seen in Fig.~\ref{fig:variance_phi_rel} from the $\text{DSE}^{(0)}$, the variance of a biased estimator can in principle drop below the unbiased CRB.
However, this comes at the expense of additional bias, so that ultimately the root mean square error 
\begin{align}
\mathrm{RMSE}\left(\hat{\varphi}_{\text{rel}}\right) = \sqrt{\left( \Delta \hat{\varphi}_{\text{rel}} \right)^2 + \left( \left\langle \hat{\varphi}_{\text{rel}} \right\rangle - \varphi_{\text{rel}}\right)^2}
\end{align}
of the estimator will stay bound from below by the unbiased CRB, see Fig.~\ref{fig:RMSE_phi_rel}. 
Therefore, it is generally considered favorable to construct estimators that reach but not fall below the unbiased CRB.
In statistics such estimators are called efficient estimators.

\subsection{Calibration efficiency}\label{sec:VI-C}
\begin{figure}
\begin{center}
\includegraphics[width=0.45\textwidth]{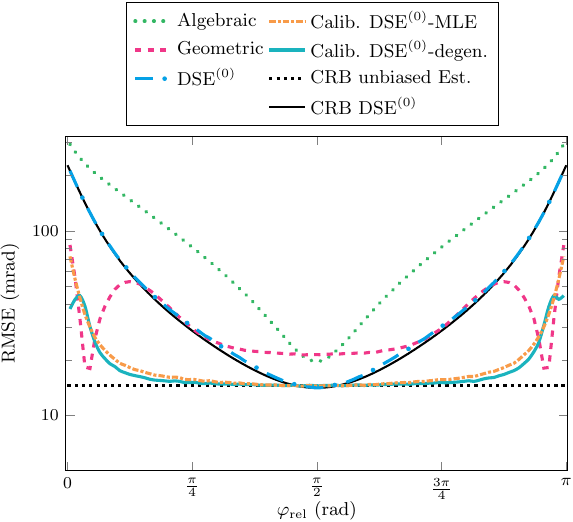}
 \end{center}
     \caption{
     Error limits in relative phase retrieval. 
    Root-mean-square error of the relative phase as a function of the true relative phase for the same methods as presented in Fig.~\ref{fig:variance_phi_rel}.
    For the $\text{DSE}^{(0)}$ the biased Cramér-Raó bound (CRB) (solid black line) can be calculated in closed form, Eq.~\eqref{eq:biased_CRB}, and is reached by the uncalibrated $\text{DSE}^{(0)}$.
    The calibrated $\text{DSE}^{(0)}$ (dashed dotted orange line for MLE and turquoise solid line for degen) can undercut this bound.
    The CRB of an unbiased estimator (dotted black line), Eq.~\eqref{eq:CRB_DP_unbia}, is the ultimate bound for the root-mean-square error of all estimators.
    The data sets and parameters used in this Figure are identical to those of Fig.~\ref{fig:sensor_calibration}.
}
    \label{fig:RMSE_phi_rel}
\end{figure}

 The CRB as well as the variance of the calibrated relative phase estimates increase near the degeneracies after calibration, see Fig.~\ref{fig:variance_phi_rel}, where the CRB is obtained by substituting $\hat{\gamma} \rightarrow \hat{\gamma}^c$ in Eq.~\eqref{eq:biased_CRB}. 
 The observed increase in variance is due to small inaccuracies $\delta \gamma= \gamma - \hat{\gamma}$ of the calibrated bias index. 
 Since the calibration, however, in theory allows to remove almost all of the bias the inflation in variance is disproportionately compensated resulting in a much smaller RMSE in comparison as shown in Fig.~\ref{fig:RMSE_phi_rel}.

Therefore, the calibration efficiency strongly depends on the magnitude of the accuracy error $\delta \gamma$.
The amount of bias removed from $\text{DSE}^{(0)}$ ($\hat{\gamma}=1$ in Eq.~\ref{eq:rel:phase:bias:asymptotic}) through imperfect calibration can be expanded in $\delta \gamma / \gamma $. 
Hence, we substitute $\hat{\gamma}^c = \gamma - \delta \gamma$ in Eq.~\eqref{eq:dp_bias_corr}, and to first order in $\delta \gamma / \gamma $ obtain
\begin{align}  \label{eq:residual_bias_calibration}
  \left\langle \hat{\varphi}_{\text{rel}}^{(0)}  \right\rangle - \left\langle \hat{\varphi}_{\text{rel}}^{c}  \right\rangle  \approx \frac{\delta \gamma}{\gamma }\cot \left(\varphi_{\text{rel}}  \right) .
\end{align}
Consequently, the calibrated statistical estimator is only asymptotically efficient on the entire domain of $\varphi_{\text{rel}} \in \left[ 0, \pi \right]$ when the error $\delta \gamma$ becomes vanishingly small. 
In the asymptotically large limit the variance converges to the unbiased CRB as $\hat{\gamma}^c \rightarrow \gamma$, see Eq.~\eqref{eq:biased_CRB}. 

In summary, calibration therefore is always favorable if the calibrated bias index $\hat{\gamma}^c$ is closer to the true bias index $\gamma$ than the estimators original  bias index $\hat{\gamma}$.

\subsection{Scaling laws of accuracy and precision}
When the analytical relative phase bias in Eq.~\eqref{eq:rel:phase:bias:asymptotic} is expanded to first order in the noise standard deviation $\sigma_{\alpha}$, we obtain a quadratic dependency of the relative phase bias on the true noise variance. Further, the CRB on the relative phase standard deviation scales linear with noise standard deviation, see Eq.~\eqref{eq:biased_CRB}. 
Thus, we rediscover the well known scaling laws for the standard deviation and bias of the relative phase with the noise standard deviation
\begin{align} \label{eq:scaling_laws_bias_variance}
  \left\langle \hat{\varphi}_{\text{rel}}\right\rangle - \varphi_{\text{rel}} &\propto \sigma_{c_{\alpha}}^2 + \sigma_{A_{\alpha}}^2 \\
  \Delta \hat{\varphi}_{\text{rel}}     &\propto \frac{\sigma_{\alpha}}{\sqrt{N_{\text{data}}}}  
\end{align}
 which are consistent with numerical findings from various ellipse fitting methods \cite{Ridley2024} \footnote{Note, close to the degeneracies the bias scaling can become effectively linear in the noise standard deviation $\sigma_{\alpha} \ll 1$ as the corresponding expansion coefficient, see Eq.~\eqref{eq:bias_first_order_in_variance}, depends on the cotangent of the true relative phase similar to Eq. \eqref{eq:residual_bias_calibration}. This leads to the local suppression of the quadratic scaling.}.

Notably, the bias scaling law remains structurally unchanged when further including residual relative phase noise with $\sigma_{\varphi_{\text{rel}}} \ll 1$ sharing similar first order terms in the residual phase noise variances, see Eq.~\eqref{eq:gamma_Def}.

\section{Discussion} \label{Conclusion}
In this section we briefly summarize our main results and discuss their impact before we address the experimental practicability of our work.
We conclude with an outlook on future research concerning the calibration of differential quantum sensors.

\subsection{Main results}
We have provided a fundamental understanding of the interplay between accuracy and precision for differential quantum sensors under the influence of technical noise. 
These insight have allowed us to derive an efficient calibration method substantially improving the accuracy of differential quantum sensors compared to previous approaches. 
Most importantly, our calibration method enables to resolve the well known systematic bias of relative phase estimation close to the degeneracies where correlated signal data ideally forms a straight line rather than an opened ellipse.

In Section~\ref{sec3}, we have introduced a statistical extraction method for the parameters of two correlated signals in terms of their first and second statistical moments. 
This direct statistical estimator depends on the signal-to-noise ratio of the sensor and provides reasonable results even for the constant order approximation that does not require any prior knowledge of the noise levels.
In case that the underlying noise variance is known, the higher-order versions of the statistical estimator enable even better estimates of the signal parameters.

In Section~\ref{sec4} we have shown that the signal-to-noise ratios are pivotal for the accuracy of the extracted signal parameters and their influence can be summarized in a dimensionless quantity called the bias index.
The sign and magnitude of the systematic bias in the estimation of signal parameters can then be attributed to the mismatch between the true and the assumed bias index.
This relation is formally captured by the so-called rules of accuracy, which relate the mean estimated and true relative phase as well as the mean estimated and true amplitudes with each other, respectively.

Based on the previous findings we have developed a sensor calibration technique for the extracted signal parameters in Section~\ref{sec5}. 
The calibration aims at retrieving an accurate estimate of the true bias index from multiple signal series. 
We have demonstrated the superior effectiveness of the calibration technique over other ellipse fitting methods and have analyzed the calibration success as a function of the signal sample size and number of signal series.  

In Section~\ref{sec6} we have presented rigorous bounds on the achievable precision of differential quantum sensors by deriving the CRB for the signal parameters under offset and amplitude noise. 
Our proposed statistical extraction methods are efficient in reaching the unbiased CRB for asymptotically signal sample sizes. 
From the CRB of the relative phase together with the first rule of accuracy we have rediscovered the well-known scaling laws of the standard deviation and bias of the relative phase in the signal sample size and noise parameter.

\subsection{Experimental practicability and applicability}

Our theory is based on the signal and noise model introduced in Section~\ref{sec:IIc} as well as the three major assumptions on noise and data sampling listed in Section~\ref{sec3}.
The signal model includes an individual noise term for every parameter, so we can be certain to have included all relevant noise sources during our analytical calculations.

The first assumption in Section~\ref{sec3} requires Gaussianity for all noise types and statistical independence of noise channels. 
In general, it is plausible to assume Gaussianity as the sum of many independent fluctuations will tend towards a Gaussian according to the Lindeberg-Feller central limit theorem regardless of the underlying distributions of the individual fluctuations. 
In addition, the statistical independence of noise channels is commonly given for separate read-out devices or time-separated detection. 
Consequently, the requirements of the first assumption are commonly fulfilled in quantum experiments.

The second assumption in Section~\ref{sec3} prohibits any time-dependent drifts or fluctuations of the noise levels.
Since any thermal or other environmental instabilities can impact the noise levels the quantum sensor thus has to be operated in a stable regime to fulfill this assumption.
For high-precision measurement campaigns this is anyway the targeted operation scheme, such that the assumption can be fulfilled in most cases at least approximately.
A proper tracking of the environmental conditions can further help to understand possible deviations and adjust the estimation process accordingly.

The third assumption in Section~\ref{sec3} requires uniform phase sampling over all phases from $0$ to $2 \pi$. 
This is again a plausible consideration as in most setups additional common phase terms can be added during the experimental sequence to ensure a proper phase scan.
In addition, phase noise also washes out the interference signal of individual quantum sensors such that the correlated differential signal traces out a full ellipse.

From a practical point of view, our findings are easily applicable in experimental or engineering setups without additional effort.
First, the direct statistical parameter estimation can be readily applied to recorded signal data to obtain estimates for the signal parameters. 
There is no need to collect additional measurement data.
Moreover, our approach integrates seamlessly into other common extraction methods such as the marginal signal density fit allowing to explicitly consider the signal-to-noise ratio in the estimation.

Second, the calibration technique only requires a moderate amount of signal data sets, ideally measured close to the degeneracy points, to achieve high levels of accuracy in a sensing campaign.
In that regard it seems however preferable to conduct a dedicated calibration campaign with a higher volume of signal data points prior to the actual sensing campaign in order to obtain an estimate of the calibrated signal-to-noise ratio as accurate and precise as possible. 
While the actual sensing campaign can rely on a much smaller volume of signal points depending on the designated accuracy and precision target.

\subsection{Outlook}

In principle, the insights gained from the analytical framework derived in this article can also be transferred to other estimation approaches like Bayesian methods and algebraic or geometric ellipse fitting.
However, while the rules of accuracy perfectly apply to the direct statistical method which allows to directly adjust the estimators signal-to-noise ratio, other methods only allow for an implicit inference of the estimators signal-to-noise ratios. 
Consequently, the coupling and simple form of both rules of accuracy becomes more complex for other methods. 
Although, our numerical results are based on synthetic data we are confident that we can provide a comprehensive benchmark analysis for our calibration technique considering real experimental data in the future.

Since, we have focused on uncorrelated noise sources throughout this article its seems worthwhile to conduct similar investigations for correlated noise as well as squeezed-states in the future \cite{zhu2023efficacy,corgier2025optimized}.

In summary, the findings and techniques presented in this article provide a complete theoretical framework for the fundamental understanding of accuracy and precision of differential quantum senors based on Lissajous mapping. 
Our findings, principles and methods can further be extended to higher dimensional Lissajous mapping which couples multiple sensors in one device~\cite{rosi2015measurement}.
Apart from the theoretical insights our theory provides, we anticipate that both the statistical extraction and calibration method introduced in this article will prove particular valuable for differential quantum sensing and high precision measurements.

\begin{acknowledgments}
We thank Daniel Derr, Nicholas Fowler, Enno Giese, Charles A. Sackett and Wolfgang P. Schleich for fruitful discussions and helpful suggestions. 
\end{acknowledgments}

\appendix

\section{Noisy sensor signal model} \label{appendix_A_noisy_signal_model_derivation}
The extracted atom numbers $N_{\alpha,\ell}$ of sensor $\alpha=\Ri,\Rii$ in readout port $\ell=1,2$ exhibit detection noise $\epsilon_{\alpha,\ell}$. 
Therefore the relative population in e.g. read-out port 1 is given by
\begin{align}
    \mathcal{X}_{\alpha,1} = \frac{N_{\alpha,1} + \epsilon_{\alpha,1} }{N_{\alpha,1}+  N_{\alpha,2} + \epsilon_{\alpha,1} + \epsilon_{\alpha,2}  }
\end{align}
and $ \mathcal{X}_{\alpha,2} = 1- \mathcal{X}_{\alpha,1}$ in readout port 2.
In order to understand the impact of the detection noise on the signal we need to map the detection noise to the noise on the signal parameters.
Assuming zero mean Gaussian detection noise $\vec{\epsilon}_{\alpha} = \left(\epsilon_{\alpha,1},\epsilon_{\alpha,2} \right)^T$ with variances $\sigma_{\alpha,\ell}^2$ we can apply the first order Delta method on the population fraction. To first order in the detection noise  $\vec{\epsilon}_{\alpha}$ we obtain
\begin{align}
 \mathcal{X}_{\alpha,1}
    & \approx  \eval{ \mathcal{X}_{\alpha,1}}_{\vec{\epsilon}_{\alpha}= 0} \nonumber \\
   &+ \eval{\frac{\partial \mathcal{X}_{\alpha,1}}{\partial  \epsilon_{\alpha,1}}}_{\vec{\epsilon}_{\alpha}= 0} \epsilon_{\alpha,1} \nonumber  \\
    &+ \eval{\frac{\partial \mathcal{X}_{\alpha,1}}{\partial  \epsilon_{\alpha,2}}}_{\vec{\epsilon}_{\alpha}= 0} \epsilon_{\alpha,2} .
\end{align}
Therefore, the effective signal is
\begin{align}
 \mathcal{X}_{\alpha,1} \approx X_{\alpha,1}   + \left(1-X_{\alpha,1} \right) \tilde{\epsilon}_{\alpha,1} - X_{\alpha,1}  \tilde{\epsilon}_{\alpha,2}
\end{align}
where $\tilde{\epsilon}_{\alpha,\ell} = \epsilon_{\alpha,\ell} / \left( N_{\alpha,1}+  N_{\alpha,2} \right)$ is the relative detection noise.
The noise contributions can be grouped to the offset and amplitude parameter so that we ultimately arrive at the effective noisy signal model
 \begin{align}
X_{\Ri}  \left( \phi  \right) &= c_{\Ri} + \epsilon_{c_{\Ri}}  + \left(A_{\Ri} + \epsilon_{A_{\Ri}} \right) \cos \left( \phi \right) \nonumber \\
X_{\Rii} \left( \phi  \right) &= c_{\Rii} + \epsilon_{c_{\Rii}} + \left(A_{\Rii} + \epsilon_{A_{\Rii}} \right) \cos \left( \phi + \varphi_{\text{rel}} + \epsilon_{\varphi_{\text{rel}}} \right)  .
\end{align}
Here, we have absorbed the phase noise into $\phi= \phi_{\Ri} + \epsilon_{\phi_{\Ri}} $ with variance $\sigma^2_{\phi}$, the offset noise is $\epsilon_{c_{\alpha}} = -\left(  \tilde{\epsilon}_{\alpha,1} + \tilde{\epsilon}_{\alpha,2}\right) c_{\alpha} + \epsilon_{\alpha,1}  $ with variance $\sigma_{c_{\alpha}}^2$,  the residual relative phase noise $\epsilon_{\varphi_{\text{rel}}} =\epsilon_{\Phi_{\Rii} } - \epsilon_{\Phi_{\Ri} } $ has variance $\sigma^2_{\varphi_{\text{rel}}}$ and the amplitude noise $\epsilon_{A_{\alpha}} = - \left(  \tilde{\epsilon}_{\alpha,1} +  \tilde{\epsilon}_{\alpha,2}\right)A_{\alpha}  $ has variance $\sigma_{A_{\alpha}}^2$.

\section{Useful relations and approximations} \label{appendix_B}

\subsection{First order in noise variance}
When we approximate the zeroth order DSE of the relative phase to first order in the true noise variance we obtain
\begin{align}
\Delta    \hat{\phi} &= \arccos \left( \frac{ \cos \left(\varphi_{\text{rel}} \right)}{ \sqrt{\left(1 + \frac{2\sigma_{\Ri}^2}{A_{\Ri}^2 } \right) \left( 1 + \frac{2\sigma_{\Rii}^2}{A_{\Rii}^2 } \right)}} \right) \\
& = \varphi_{\text{rel}} + \left( \frac{\sigma_{\Ri}^2}{A_{\Ri}^2 } + \frac{\sigma_{\Rii}^2}{A_{\Ri}^2 } \right)  \cot \left(\varphi_{\text{rel}} \right) \, + \mathcal{O} \left(\sigma_{\alpha}^4 \right).
\end{align}
In Fig.~\ref{fig:first_rule_of_accuracy} the relation is plotted against the underlying true relative phase showing the divergence at the degneracies due to the cotangent.

The associated bias of the corresponding relative phase estimates follows
\begin{align} \label{eq:bias_first_order_in_variance}
   \left\langle \hat{\varphi}_{\text{rel}}\right\rangle - \varphi_{\text{rel}} =  \left( \frac{1}{A_{\Ri}^2 } + \frac{1}{A_{\Ri}^2 } \right)  \cot \left(\varphi_{\text{rel}} \right) \, \sigma^2 + \mathcal{O} \left( \sigma^4 \right)
\end{align}
which explains the effective linear scaling in the noise standard deviation near the degeneracies opposed to the actual quadratic scaling in Eq.~\eqref{eq:scaling_laws_bias_variance}.

\subsection{Signal-to-noise ratio and bias factor}
For equal signal-to-noise ratios $\mathrm{SNR}$ in Eq.~\eqref{eq:xi_Def} we obtain
\begin{align}
    \mathrm{SNR} = \sqrt{\frac{2\gamma}{1-\gamma}}.
\end{align} 
Since, $  \gamma \geq \abs{\rho_{{\Ri}, {\Rii}}}$ the signal-to-noise ratio is bounded from below as
\begin{align}
 \mathrm{SNR} \geq \sqrt{\frac{2\rho}{1-\rho}}.
\end{align}
Consequently,  the CRB of an unbiased estimator of the relative phase $\operatorname{CRB}_0 [ \varphi_{\text{rel}} ] $ is likewise bounded from above
\begin{align}
    \operatorname{CRB}_0 [ \varphi_{\text{rel}} ] = \frac{4}{N_{\text{data}}} \frac{1}{\text{SNR}^2}\leq \frac{2}{N_{\text{data}}} \frac{1-\rho}{\rho} 
\end{align}
with equality if and only if the true relative phase is equal to $0$ or $\pi$.
Similiarly, the noise variance is bounded from above
\begin{align}
\sigma^2 &\leq  \frac{A_{\alpha}^2 }{2} \frac{1-\rho}{\rho} . 
\end{align}
At the degeneracies one can therefore accurately extract the noise variance and unbiased CRB of the relative phase. Alternatively, one can use the estimate of the true bias index $\hat{\gamma}^c$ to obtain the CRB and the offset variance.

\section{Statistical moments under QPN}
When all technical noise sources have been eliminated the differential readout is still fundamentally limited by quantum projection noise (QPN).
Considering an ensemble of $N$ identical, unentangled two-level systems prepared in a superposition, the total number of of excited particles follows a binomial distribution. Since the total number of particles $N$ is typically rather large the binomial distribution is effectivly Gaussian. Therefore, the relative populations $X_{\alpha} $ exhibit Gaussian fluctuations with mean zero and variance $X_{\alpha} (1-X_{\alpha})/N$. 

We can calculate the statistical moments of the signals in Eq.~\eqref{eq:model_noisy_ellipse} under QPN similarly to before. 
The signal offsets given by the expectation value of each signal  
\begin{align} \label{eq:app_signal_Exp_Value}
 \left\langle  X_{\alpha} \right\rangle  &= c_{\alpha} 
\end{align}
remain unbiased as the fundamental fluctuations from QPN average out in the first moment.

The signal variances again are calculated from the expectation value of the squared  deviation from the mean $\left(\delta X_{\alpha} \right)^2 = \left(X_{\alpha}  - \langle X_{\alpha}  \rangle\right)^2 $ which yields
\begin{align}\label{eq:app_signal_variance}
\left( \Delta X_{\alpha}  \right)^2  &=   \left\langle  \left(\delta X_{\alpha}\right)^2  \right\rangle \nonumber \\
&= \frac{A_{\alpha}^2}{2} + \frac{1}{N} \left( c_{\alpha}  -c_{\alpha}^2 - \frac{A_{\alpha}^2}{2} \right).
\end{align}
Similar to the offsets the signals covariance 
\begin{align} \label{eq:app_signal_covariance_resid_phase_noise}
\mathrm{cov} \left( X_{\Ri}, X_{\Rii} \right) &=  \langle \delta X_{\Ri} \delta X_{\Rii}\rangle \nonumber \\  
   &=\frac{A_{\Ri} A_{\Rii}}{2}      \cos \left(  \varphi_{\text{rel}}\right)  
\end{align}
remains unchanged if both sensors are unentangled.

The signals correlation coefficient under QPN is given by
\begin{align} \label{eq:app_signal_correlation_coefficient}
   \rho_{{\Ri},{\Rii}} &= \frac{\mathrm{cov} \left( X_{\Ri}, X_{\Rii} \right)}{\Delta X_{\Ri} \Delta X_{\Rii}} \nonumber \\
   &= \gamma_{\text{QPN}} \cos \left(\varphi_{\text{rel}} \right)
\end{align}
with 
\begin{align} \label{eq:app_gamma_Def}
\gamma_{\text{QPN}}   &= \frac{1 }{\sqrt{\left( 1 + \frac{2 \sigma_{\text{QPN},\Ri}^2}{ A_{\Ri}^2}  \right)\left( 1 +  \frac{\sigma_{\text{QPN},\Rii}^2}{ A_{\Rii}^2}    \right)}}
\end{align}
where $\sigma_{\text{QPN},\Ri}^2 =\left( c_{\alpha}  -c_{\alpha}^2 - A_{\alpha}^2 / 2 \right) / N$.
The magnitude of the effective QPN variance therefore is at least $1/8N$ and at most $1/4N$ if the setup is balanced meaning $ c_{\alpha} = 1/2$. 
The corresponding signal-to-noise ratio is at most $\sqrt{2N}$.

In conclusion QPN can be included or considered individually in our theoretical framework without any compromise. 

\section{Error scaling of the bias index}
Here, we discuss how the number of relative phase estimates $m$ affects the accuracy when estimating the bias index using the MLE from Eq. \eqref{eq:MLE_gamma} assuming the negligible relative phase variance.
When the underlying true relative phase values are sampled from a uniform distribution the observed correlation coefficients follow an arcsine distribution with support $\left(-\gamma, \gamma \right)$. 
This allows to calculate how many estimates of the sample $m$ will probably lie within a distance of $\delta \gamma= \gamma - \hat{\gamma}$ to the true bias index.
The associated probability that any observed correlation $\hat{\rho}_{{\Ri},{\Rii}}$ lies within $\left( -\gamma + \delta \gamma,\gamma - \delta \gamma \right)$ is given by
\begin{align}
P \left( \abs{\hat{\rho}_{{\Ri}, {\Rii}}} \leq \gamma - \delta \gamma \right) &= \int_{-\gamma + \delta \gamma}^{\gamma - \delta \gamma} \frac{ \mathrm{d} \hat{\rho}_{{\Ri},{\Rii}} }{ \pi \sqrt{\gamma^2 - \hat{\rho}_{{\Ri},{\Rii}}^2}} \nonumber \\
&= \frac{2}{\pi} \arcsin \left( 1 - \frac{\delta \gamma}{\gamma} \right).
\end{align} 
Consequently, the probability that at least one out of the $m$ estimates $\hat{\rho}_{{\Ri},{\Rii}}$ falls outside of $\left( -\gamma + \delta \gamma,\gamma - \delta \gamma \right)$ is given by 
\begin{align}
    1 - P \left( \abs{\hat{\rho}_{{\Ri}, {\Rii}}}\leq \gamma - \delta \gamma \right)^m . 
\end{align}
By requiring that this probability is greater or equal to $p$ we can solve the inequality for $m$ and obtain the required number of estimates for a given $p$ and $\delta \gamma / \gamma$
\begin{align}
m \geq \frac{\log \left(1 - p \right)}{\log \left(\frac{2}{\pi} \arcsin \left( 1 - \frac{\delta \gamma}{\gamma} \right) \right)}.
\end{align}
This allows to roughly calculate how many estimates $m$ are necessary so that with probability $p$ the estimate of the true bias index using the MLE from Eq.~\eqref{eq:MLE_gamma} will be at most $\delta \gamma$ away from the actual true bias index, see TABLE \ref{table:number_of_estimates}.

In addition we can give the p-level confidence bounds of the relative error for the estimated bias index using the MLE
\begin{align}
 \left[ 0, 1- \sin \left( \frac{\pi \left(1-p\right)^{m^{-1}} }{2} \right) \right].
\end{align}
This result can also be applied to the estimated signal-to-noise ratios in Fig.~\ref{fig:rel_error_snr}b 
when changing the variables from $\delta \gamma /\gamma$ to $\delta \mathrm{SNR} /\mathrm{SNR}$.

\begin{table}[ht] 
\centering
\caption{Required estimates $m$ of $\hat{\varphi}_{\text{rel},i} $ so that $ \hat{\gamma}^c \in \left( \gamma - \delta \gamma, \gamma \right]$}
\begin{tabular}{c|c|c|c|c|c|c|c}
     $1-p$ / $\frac{\delta \gamma}{\gamma}$&  0.05&  0.01&  0.005&  0.001&    0.0005&  0.0001& \\ \hline
     $90\%$&  11& 25 & 35 &  80& 114& 255& \\ \hline
     $95 \%$& 14 &  32&  46&  104& 148& 332& \\ \hline
      $99\%$&  20&  49&  70&  160& 227& 510& \\ \hline
     $99.9\%$&  31&  74&  105&  240&  340& 764& \\ \hline
     $99.99\%$& 41 & 98 &  140&  319&  453& 1019& \\ 
\end{tabular}\label{table:number_of_estimates}
\end{table}

\section{Cramer-Raó bound derivation}
\subsection{Unbiased estimators} \label{Appendix_CRB_unbiased}
The Fisher-Information Matrix (FIM) $\mathcal{I} \left(\boldsymbol{\theta} \right)$ of the signal parameter vector $\boldsymbol{\theta} = \left( c_{\Ri}, c_{\Rii}, A_{\Ri}, A_{\Rii}, \phi, \varphi_{\text{rel}} \right)^T$ has dimensions $6\times 6$. In order to aggregate all information available from every data point we have to sum over the Fisher information $I$ of every single signal data point.
Thus, we obtain the components of the FIM from
\begin{align} \label{eq:app_FIM_sum}
    \mathcal{I}_{k,\ell} = \sum_{i=1}^{ N_{\text{data}} } \eval{I_{k,\ell} }_{\phi=\phi_i} ,
\end{align}
where $k,\ell=1,...,6$ refer to the entries of the parameter vector and $\phi_i$ is the phase of data point $i$.
The Fisher information matrix components we need to calculate for every data points are defined as
\begin{align} \label{eq:appendix_Fisher_info_matrix}
    I_{k,\ell}  &=  {\frac {\partial {\boldsymbol {X}_{0}}^{T}}{\partial \theta _{k}}}{\mathrm{Cov}^{-1} \left(\boldsymbol {\varepsilon} \right)}{\frac {\partial {\boldsymbol {X }_{0}}}{\partial \theta _{\ell}}} \nonumber \\
    &+{\frac {1}{2}}\operatorname {tr} \left({\mathrm{Cov}^{-1} \left(\boldsymbol {\varepsilon} \right)}{\frac {\partial\mathrm{Cov} \left(\boldsymbol {\varepsilon} \right)}{\partial \theta _{k}}}{\mathrm{Cov}^{-1} \left(\boldsymbol {\varepsilon} \right)}{\frac {\partial \mathrm{Cov} \left(\boldsymbol {\varepsilon} \right)}{\partial \theta _{\ell}}}\right) ,
\end{align}
where $ \boldsymbol {X} \left( \phi  \right) = \boldsymbol {X}_{0} \left( \phi  \right) + \boldsymbol {\varepsilon}$ is the vector of the parametric signal model defined in Eq.~\eqref{eq:param_ellipse_model} with the noise free signal part
\begin{align}
   \boldsymbol {X}_{0} \left( \phi  \right) &= \begin{pmatrix}
        c_{\Ri} + A_{\Ri} \cos \left( \phi \right) \\
c_{\Rii} + A_{\Rii} \cos \left( \phi + \varphi_{\text{rel}}\right) 
    \end{pmatrix} 
\end{align}
and the noise vector 
\begin{align}
    \boldsymbol {\varepsilon} = \begin{pmatrix}
        \epsilon_{c_{\Ri}}  + \epsilon_{A_{\Ri}}  \cos \left( \phi \right) \\
        \epsilon_{c_{\Rii}}  + \epsilon_{A_{\Rii}}  \cos \left( \phi  + \varphi_{\text{rel}} + \epsilon_{\varphi_{\text{rel}}}\right)
    \end{pmatrix} .
\end{align}
Here, $\boldsymbol {\varepsilon}$ contains the Gaussian offset $ \epsilon_{c_{\alpha}}$ and amplitude $ \epsilon_{A_{\alpha}}$ noise  added to the signals.
Note, the relative phase noise $\epsilon_{\varphi_{\text{rel}}}$ in $ \epsilon_{c_{\Rii}}$ appears non-linearly in the cosine which makes an exact treatment unviable. Although linearization allows to approximate the effects of relative phase noise we assume proper common-mode phase noise suppression with $\epsilon_{\varphi_{\text{rel}}}=0$ during the subsequent derivation. 

Consequently,
\begin{align}
    \mathrm{Cov} \left(\boldsymbol {\varepsilon} \right) &= \begin{pmatrix}
       \left\langle \varepsilon_{\Ri}^2 \right\rangle -  \left\langle\varepsilon_{\Ri} \right\rangle^2   & \mathrm{cov} \left(\varepsilon_{\Ri}, \varepsilon_{\Rii}\right) \\
         \mathrm{cov} \left(\varepsilon_{\Ri}, \varepsilon_{\Rii}\right) & \left\langle \varepsilon_{\Rii}^2 \right\rangle -  \left\langle\varepsilon_{\Rii} \right\rangle^2  
    \end{pmatrix} \nonumber \\
    &= \begin{pmatrix}
      \sigma_{c_{\Ri}}^2  + \sigma_{A_{\Ri}}^2  \cos^2 \left( \phi \right)  & 0 \nonumber \\
         0 & \sigma_{c_{\Rii}}^2  + \sigma_{A_{\Rii}}^2  \cos^2 \left( \phi +  \varphi_{\text{rel}}  \right)  
    \end{pmatrix} \\
    &= \begin{pmatrix}
      \sigma_{\varepsilon_{\Ri}}^2   & 0 \\
         0 &   \sigma_{\varepsilon_{\Rii}}^2 
    \end{pmatrix}
\end{align}
with 
\begin{align}
    \varepsilon_{\Ri} &= \epsilon_{c_{\Ri}}  + \epsilon_{A_{\Ri}}  \cos \left( \phi \right) \\
     \varepsilon_{\Rii} &= \epsilon_{c_{\Rii}}  + \epsilon_{A_{\Rii}}  \cos \left( \phi  + \varphi_{\text{rel}} \right) .
\end{align}
The Jacobian of the noise free signal with respect to the signal parameters is given by
\begin{align}
    \frac {\partial {\boldsymbol {X}_{0}}^{T}}{\partial \boldsymbol {\theta}}  =  \begin{pmatrix}
1  & 0  \\
0  & 1 \\
\cos(\phi)   & 0   \\
0   & \cos(\phi + \varphi_{\text{rel}} )   \\
-A_{\Ri} \sin(\phi) & -A_{\Rii} \sin(\phi + \varphi_{\text{rel}} )   \\
0 & -A_{\Rii} \sin(\phi + \varphi_{\text{rel}} )   
\end{pmatrix} .
\end{align}

\begin{widetext}
Therefore, we can calculate the matrix product of the the first term in Eq.~\eqref{eq:appendix_Fisher_info_matrix} and obtain
\begin{align}
    {\frac {\partial {\boldsymbol {X}_{0}}^{T}}{\partial \theta _{k}}}{\mathrm{Cov}^{-1} \left(\boldsymbol {\varepsilon} \right)}{\frac {\partial {\boldsymbol {X }_{0}}}{\partial \theta _{\ell}}}  &= \begin{pmatrix}
   \sigma_{\varepsilon_{\Ri}}^{-2}   & 0  &  \sigma_{\varepsilon_{\Ri}}^{-2} \operatorname{c}_{1,0} & 0 & -  \sigma_{\varepsilon_{\Ri}}^{-2}A_{\Ri} \operatorname{s}_{1,0} & 0\\ 
       0  &  \sigma_{\varepsilon_{\Rii}}^{-2}  & 0 & \sigma_{\varepsilon_{\Rii}}^{-2} \operatorname{c}_{1,1} & -\sigma_{\varepsilon_{\Rii}}^{-2} A_{\Rii} \operatorname{s}_{1,1}  & -\sigma_{\varepsilon_{\Rii}}^{-2} A_{\Rii} \operatorname{s}_{1,1}  \\ 
           \sigma_{\varepsilon_{\Ri}}^{-2} \operatorname{c}_{1,0}  & 0  &  \sigma_{\varepsilon_{\Ri}}^{-2} \operatorname{c}_{1,0}^2 & 0 &   -\frac{1}{2} \sigma_{\varepsilon_{\Ri}}^{-2} A_{\Ri} \operatorname{s}_{2,0} & 0\\ 
             0  &  \sigma_{\varepsilon_{\Rii}}^{-2} \operatorname{c}_{1,1} & 0 & \sigma_{\varepsilon_{\Rii}}^{-2}\operatorname{c}_{1,1}^2 & -\frac{1}{2}\sigma_{\varepsilon_{\Rii}}^{-2} A_{\Rii} \operatorname{s}_{2,2}  & -\frac{1}{2}\sigma_{\varepsilon_{\Rii}}^{-2} A_{\Rii} \operatorname{s}_{2,2}  \\ 
               - \sigma_{\varepsilon_{\Ri}}^{-2}A_{\Ri} \operatorname{s}_{1,0}  & -\sigma_{\varepsilon_{\Rii}}^{-2} A_{\Rii}\operatorname{s}_{1,1}   &  -\frac{1}{2}\sigma_{\varepsilon_{\Ri}}^{-2} A_{\Ri} \operatorname{s}_{2,0} & -\frac{1}{2} \sigma_{\varepsilon_{\Rii}}^{-2} A_{\Rii} \operatorname{s}_{2,2} &   \sigma_{\varepsilon_{\Ri}}^{-2}A_{\Ri}^2 \operatorname{s}_{1,0}^2 +\sigma_{\varepsilon_{\Rii}}^{-2} A_{\Rii}^2 \operatorname{s}_{1,1}^2 &  \sigma_{\varepsilon_{\Rii}}^{-2} A_{\Rii}^2 \operatorname{s}_{1,1}^2 \\
              0  &  -\sigma_{\varepsilon_{\Rii}}^{-2} A_{\Rii} \operatorname{s}_{1,1}  & 0 & -\frac{1}{2} \sigma_{\varepsilon_{\Rii}}^{-2} A_{\Rii} \operatorname{s}_{2,2} & \sigma_{\varepsilon_{\Rii}}^{-2} A_{\Rii}^2 \operatorname{s}_{1,1}^2  & \sigma_{\varepsilon_{\Rii}}^{-2} A_{\Rii}^2 \operatorname{s}_{1,1}^2 
\end{pmatrix}
\end{align}
where $\operatorname{s}_{p,q}^n = \sin^n (p \cdot \phi + q \cdot \varphi_{\text{rel}} ) $
and $\operatorname{c}_{p,q}^n = \cos^n (p \cdot \phi + q \cdot \varphi_{\text{rel}} ) $.

To evaluate the sum in Eq.~\eqref{eq:app_FIM_sum} for a discrete sample with $N_{\text{data}}$ signal points or phase values $\phi_i$ we replace the sum over all data points or phase values by an integral 
\begin{align}
    \sum_{i=1}^{N_{\text{data}}}  \rightarrow \int_{0}^{2 \pi} \mathrm{d}\phi
\end{align} 
where $2 \pi / N_{\text{data}} \rightarrow \mathrm{d}\phi $ for sufficiently large $N_{\text{data}}$.

Since
\begin{align}
       \int_{0}^{2 \pi} \mathrm{d}\phi \,  \sigma_{\varepsilon_{\alpha}}^{-2} \operatorname{s}_{p,q} =  \int_{0}^{2 \pi} \mathrm{d}\phi \,  \sigma_{\varepsilon_{\alpha}}^{-2} \operatorname{c}_{p,q} = 0
\end{align}
we only need to integrate the entries of the following block diagonal matrix
\begin{align}
 \begin{pmatrix}
   \sigma_{\varepsilon_{\Ri}}^{-2}   & 0  &  0 & 0 & 0 & 0\\ 
       0  &  \sigma_{\varepsilon_{\Rii}}^{-2}  & 0 & 0 & 0 & 0 \\ 
          0 & 0  &  \sigma_{\varepsilon_{\Ri}}^{-2} \operatorname{c}_{1,0}^2 & 0 &   0 & 0\\ 
             0  & 0 & 0 & \sigma_{\varepsilon_{\Rii}}^{-2}\operatorname{c}_{1,1}^2 & 0  &0  \\ 
          0  & 0 & 0 & 0 &   \sigma_{\varepsilon_{\Ri}}^{-2}A_{\Ri}^2 \operatorname{s}_{1,0}^2 +\sigma_{\varepsilon_{\Rii}}^{-2} A_{\Rii}^2 \operatorname{s}_{1,1}^2 &  \sigma_{\varepsilon_{\Rii}}^{-2} A_{\Rii}^2 \operatorname{s}_{1,1}^2 \\ 
              0  & 0 & 0 & 0 & \sigma_{\varepsilon_{\Rii}}^{-2} A_{\Rii}^2 \operatorname{s}_{1,1}^2  & \sigma_{\varepsilon_{\Rii}}^{-2} A_{\Rii}^2 \operatorname{s}_{1,1}^2  
\end{pmatrix}.
\end{align}
Essentially, there are only three distinct integrals we have to solve:
\begin{align}
    \int_{0}^{2 \pi} \mathrm{d}\phi \,  \sigma_{\varepsilon_{\alpha}}^{-2}  &=     \int_{0}^{2 \pi} \frac{\mathrm{d}\phi } {\sigma_{c_{\alpha}}^2  + \sigma_{A_{\alpha}}^2  \cos^2 \left( \phi \right) } = \frac{2\pi}{\sqrt{\sigma_{c_{\alpha}}^2 \left(\sigma_{c_{\alpha}}^2 +  \sigma_{A_{\alpha}}^2\right)}} \\
      \int_{0}^{2 \pi} \mathrm{d}\phi \,  \sigma_{\varepsilon_{\alpha}}^{-2} \cos^2 \left( \phi \right)   &=    \int_{0}^{2 \pi} \mathrm{d}\phi \, \frac{\cos^2 \left( \phi \right)} {\sigma_{c_{\alpha}}^2  + \sigma_{A_{\alpha}}^2  \cos^2 \left( \phi \right) } = \frac{2 \pi}{\sigma_{A_{\alpha}}^2 } \left(1- \sqrt{ \frac{\sigma_{c_{\alpha}}^2 }{\sigma_{c_{\alpha}}^2 + \sigma_{A_{\alpha}}^2} } \right) \\
      \int_{0}^{2 \pi} \mathrm{d}\phi \,  \sigma_{\varepsilon_{\alpha}}^{-2} \sin^2 \left( \phi \right)   &=    \int_{0}^{2 \pi} \mathrm{d}\phi \, \frac{1-\cos^2 \left( \phi \right)} {\sigma_{c_{\alpha}}^2  + \sigma_{A_{\alpha}}^2  \cos^2 \left( \phi \right) } = \frac{2 \pi}{\sigma_{A_{\alpha}}^2 } \left(\sqrt{1+ \frac{\sigma_{A_{\alpha}}^2 }{\sigma_{c_{\alpha}}^2}} -1 \right),
\end{align}
where 
\begin{align}
       \int_{0}^{2 \pi} \mathrm{d}\phi \,  \sigma_{\varepsilon_{\alpha}}^{-2} \operatorname{s}_{1,1}^2 &=  \int_{0}^{2 \pi} \mathrm{d}\phi \,  \sigma_{\varepsilon_{\alpha}}^{-2} \operatorname{s}_{1,0}^2 \\
          \int_{0}^{2 \pi} \mathrm{d}\phi \,  \sigma_{\varepsilon_{\alpha}}^{-2} \operatorname{c}_{1,1}^2 &=  \int_{0}^{2 \pi} \mathrm{d}\phi \,  \sigma_{\varepsilon_{\alpha}}^{-2} \operatorname{c}_{1,0}^2.
\end{align}

The second-term in Eq.~\eqref{eq:appendix_Fisher_info_matrix} involving the trace only gives contributions for the derivatives with respect to $\phi$ and $\varphi_{\text{rel}}$. 
When we integrate the three non-vanishing trace terms we obtain
\begin{align}
    {\frac {1}{2}} \int_{0}^{2 \pi} \mathrm{d}\phi \,\operatorname {tr} \left({\mathrm{Cov}^{-1} \left(\boldsymbol {\varepsilon} \right)}{\frac {\partial\mathrm{Cov} \left(\boldsymbol {\varepsilon} \right)}{\partial \phi}}{\mathrm{Cov}^{-1} \left(\boldsymbol {\varepsilon} \right)}{\frac {\partial \mathrm{Cov} \left(\boldsymbol {\varepsilon} \right)}{\partial \phi}}\right) &= \frac{2\pi \sigma_{c_{\Ri}}^3 (\sqrt{\sigma_{c_{\Ri}}^2+\sigma_{A_{\Ri}}^2} - \sigma_{c_{\Ri}})^2}{\sigma_{A_{\Ri}}^4 \sqrt{\sigma_{c_{\Ri}}^2+\sigma_{A_{\Ri}}^2}} + \frac{2\pi \sigma_{c_{\Rii}}^3 (\sqrt{\sigma_{c_{\Rii}}^2+\sigma_{A_{\Rii}}^2} - \sigma_{c_{\Rii}})^2}{\sigma_{A_{\Rii}}^4 \sqrt{\sigma_{c_{\Rii}}^2+\sigma_{A_{\Rii}}^2}} \\
      {\frac {1}{2}} \int_{0}^{2 \pi} \mathrm{d}\phi \, \operatorname {tr} \left({\mathrm{Cov}^{-1} \left(\boldsymbol {\varepsilon} \right)}{\frac {\partial\mathrm{Cov} \left(\boldsymbol {\varepsilon} \right)}{\partial \phi}}{\mathrm{Cov}^{-1} \left(\boldsymbol {\varepsilon} \right)}{\frac {\partial \mathrm{Cov} \left(\boldsymbol {\varepsilon} \right)}{\partial \varphi_{\text{rel}}}}\right) &=  \frac{2\pi \sigma_{c_{\Rii}}^3 (\sqrt{\sigma_{c_{\Rii}}^2+\sigma_{A_{\Rii}}^2} - \sigma_{c_{\Rii}})^2}{\sigma_{A_{\Rii}}^4 \sqrt{\sigma_{c_{\Rii}}^2+\sigma_{A_{\Rii}}^2}} \\
        {\frac {1}{2}} \int_{0}^{2 \pi} \mathrm{d}\phi \, \operatorname {tr} \left({\mathrm{Cov}^{-1} \left(\boldsymbol {\varepsilon} \right)}{\frac {\partial\mathrm{Cov} \left(\boldsymbol {\varepsilon} \right)}{\partial \varphi_{\text{rel}}}}{\mathrm{Cov}^{-1} \left(\boldsymbol {\varepsilon} \right)}{\frac {\partial \mathrm{Cov} \left(\boldsymbol {\varepsilon} \right)}{\partial \varphi_{\text{rel}}}}\right) &=  \frac{2\pi \sigma_{c_{\Rii}}^3 (\sqrt{\sigma_{c_{\Rii}}^2+\sigma_{A_{\Rii}}^2} - \sigma_{c_{\Rii}})^2}{\sigma_{A_{\Rii}}^4 \sqrt{\sigma_{c_{\Rii}}^2+\sigma_{A_{\Rii}}^2}}.
\end{align}

Since the first four $1 \cross 1$ blocks of the FIM form a $4 \cross 4$  diagonal matrix which is trivially inverted we only have to find the inverse of the bottom right $2 \cross 2$ block matrix.
For the sake of clarity we rewrite the $2 \cross 2$ block matrix as
\begin{align}
    \begin{pmatrix}
        Q_1 + Q_2 & Q_2 \\
        Q_2 & Q_2
    \end{pmatrix}
\end{align}
where
\begin{align}
    Q_1 &= {A_{\Ri}}^2 \frac{2 \pi}{\sigma_{A_{\Ri}}^2 } \left(\sqrt{1+ \frac{\sigma_{A_{\Ri}}^2 }{\sigma_{c_{\Ri}}^2}} -1 \right)  +  \frac{2\pi \sigma_{c_{\Ri}}^3 (\sqrt{\sigma_{c_{\Ri}}^2+\sigma_{A_{\Ri}}^2} - \sigma_{c_{\Ri}})^2}{\sigma_{A_{\Ri}}^4 \sqrt{\sigma_{c_{\Ri}}^2+\sigma_{A_{\Ri}}^2}} \\
    Q_2 &=   {A_{\Rii}}^2\frac{2 \pi}{\sigma_{A_{\Rii}}^2 } \left(\sqrt{1+ \frac{\sigma_{A_{\Rii}}^2 }{\sigma_{c_{\Rii}}^2}} -1 \right) + \frac{2\pi \sigma_{c_{\Rii}}^3 (\sqrt{\sigma_{c_{\Rii}}^2+\sigma_{A_{\Rii}}^2} - \sigma_{c_{\Rii}})^2}{\sigma_{A_{\Rii}}^4 \sqrt{\sigma_{c_{\Rii}}^2+\sigma_{A_{\Rii}}^2}}.
\end{align}
The inverse of this matrix is given by
\begin{align}
    \begin{pmatrix}
       \frac{1}{Q_1}& - \frac{1}{Q_1} \\
        - \frac{1}{Q_1} &  \frac{1}{Q_1} +  \frac{1}{Q_2}
    \end{pmatrix} .
\end{align}

Finally, we arrive at the diagonal elements of the inverse FIM matrix which bound the estimators variances from below. The estimated signal parameter therefore can be at most as precise as
\begin{align} \label{eq:appendix_unbiased_CRB}
    \left( \Delta \hat{c}_{\alpha} \right)^2 & \geq \frac{\sigma_{c_{\alpha}} \sqrt{ \sigma_{c_{\alpha}}^2 +  \sigma_{A_{\alpha}}^2}}{N_{\text{data}}} \approx  \frac{\sigma_{c_{\alpha}}^2}{N_{\text{data}}} +   \frac{\sigma_{A_{\alpha}}^2}{2N_{\text{data}}} + \mathcal{O} \left( \sigma_{A_{\alpha}}^4 \right)\\
     \left( \Delta \hat{A}_{\alpha} \right)^2 & \geq \frac{\sigma_{A_{\alpha}}^2}{N_{\text{data}}} \frac{ \sqrt{\sigma_{c_{\alpha}}^2 + \sigma_{A_{\alpha}}^2}}{ \sqrt{\sigma_{c_{\alpha}}^2 + \sigma_{A_{\alpha}}^2} -  \sigma_{c_{\alpha}} } \approx \frac{2 \sigma_{c_{\alpha}}^2 }{N_{\text{data}}} + \frac{3\sigma_{A_{\alpha}}^2}{2 N_{\text{data}}} + \mathcal{O} \left( \sigma_{A_{\alpha}}^4 \right) \\
     \left( \Delta \hat{\varphi}_{\text{rel}}\right)^2 & \geq \frac{2 \pi}{N_{\text{data}}} \left( \frac{1}{Q_1} +  \frac{1}{Q_2} \right) \approx \frac{1}{N_{\text{data}}} \left( \frac{\sigma_{c_{\Ri}}^2 + \sigma_{A_{\Ri}}^2 + \sigma_{c_{\Ri}} \sqrt{\sigma_{c_{\Ri}}^2 + \sigma_{A_{\Ri}}^2 }}{A_{\Ri}^2} + \frac{\sigma_{c_{\Rii}}^2 + \sigma_{A_{\Rii}}^2 + \sigma_{c_{\Rii}} \sqrt{\sigma_{c_{\Rii}}^2 + \sigma_{A_{\Rii}}^2}}{A_{\Rii}^2}  \right) + \mathcal{O} \left( \sigma_{c_{\alpha}}^4 , \sigma_{c_{\alpha}}^2 \sigma_{A_{\alpha}}^2 \sigma_{A_{\alpha}}^4 \right) 
\end{align}
when the estimators are unbiased.

For $\sigma_{c_{\alpha}} \gg \sigma_{A_{\alpha}}$ we can approximate the square-root terms to first order and obtain the linearized CRB of the relative phase in the noise variances
\begin{align}
     \left( \Delta \hat{\varphi}_{\text{rel}}\right)^2 & \geq \frac{2}{N_{\text{data}}} \left( \frac{\sigma_{c_{\Ri}}^2}{A_{\Ri}^2} + \frac{\sigma_{c_{\Rii}}^2}{A_{\Rii}^2} + \frac{3 \sigma_{A_{\Ri}}^2}{4A_{\Ri}^2}   + \frac{3 \sigma_{A_{\Rii}}^2}{4A_{\Rii}^2}  \right) + \mathcal{O} \left( \sigma_{c_{\alpha}}^4 , \sigma_{c_{\alpha}}^2 \sigma_{A_{\alpha}}^2 \sigma_{A_{\alpha}}^4 \right) .
\end{align}
As a result also the precision is governed by the signal-to-noise ratios. 

\end{widetext}

\subsection{Biased estimators} \label{appendix_CRB_biased}
In the more general case that the estimator $\boldsymbol{\hat{\theta}}$ of $\boldsymbol{\theta} = \left( c_{\Ri}, c_{\Rii}, A_{\Ri}, A_{\Rii}, \phi, \varphi_{\text{rel}} \right)^T$ is biased the CRB for the covariance matrix is obtained by a congruence transformation of the inverse FIM of the unbiased estimators
\begin{align}
    \boldsymbol{\Sigma}_{\boldsymbol{\hat{\theta}}} \geq  \boldsymbol{\chi} \left( \boldsymbol{\theta} \right) \mathcal{I}^{-1} \left( \bm{\theta}\right) \boldsymbol{\chi} \left( \boldsymbol{\theta} \right)^T ,
\end{align}
where $\boldsymbol{\chi} \left( \boldsymbol{\theta} \right) $ is the Jacobian of the expectation vector $\left\langle \boldsymbol{\hat{\theta}} \right\rangle$ with entries $\chi_{k, \ell} = \partial_{\theta_{\ell}}  \left\langle \hat{\theta}_k \right\rangle$. \\
For the statistical estimators the expected values for the offsets, amplitudes and relative phase are given by the rules of accuracy. 
Therefore, the Jacobi matrix $\boldsymbol{\chi} \left( \boldsymbol{\theta} \right)$ and consequently the covariance matrix can be calculated analytically. 

For the direct statistical estimators of the signal parameters
\begin{align}
\left\langle \hat{c}_{\alpha} \right\rangle &= {c}_{\alpha} \\
\left\langle \hat{A}_{\alpha} \right\rangle  &= \sqrt{A_{\alpha}^2 + 2 \sigma^2} \\
\left\langle \hat{\varphi}_{\text{rel}} \right\rangle &=  \arccos \left( \frac{ \cos \left(\varphi_{\text{rel}} \right)}{ \sqrt{\left(1 + \frac{2\sigma_{\Ri}^2}{A_{\Ri}^2 } \right) \left( 1 + \frac{2\sigma_{\Rii}^2}{A_{\Rii}^2 } \right)}} \right)
\end{align}
we can analytically calculate the corresponding partial derivatives and obtain
\begin{align}
\chi_{1, \ell} &= \left(1, 0, 0, 0, 0, 0 \right)^T   \\
\chi_{2, \ell} &= \left(0, 1, 0, 0, 0, 0 \right)^T  \\
\chi_{3, \ell} &= \left(0, 0, \frac{A_{\Ri}}{\sqrt{A_{\Ri}^2 + 2 \sigma_{\Ri}^2}} , 0, 0, 0 \right)^T   \\
\chi_{4, \ell} &= \left(0, 0, 0,\frac{A_{\Rii}}{\sqrt{A_{\Rii}^2 + 2 \sigma_{\Rii}^2}} , 0, 0 \right)^T  \\
\chi_{5, \ell} &= \left(0, 0, 0, 0, 0, 0 \right)^T \\
\chi_{6, 1} &= \chi_{6, 2} = 0  \\
\chi_{6, 3} &= -\frac{2 \gamma \sigma_{\Ri}^2 \cos \left( \varphi_{\text{rel}} \right)}{A_{\Ri} (2 \sigma_{\Ri}^2 + A_{\Ri}^2) \sqrt{1 - \gamma^2 \cos^2 \left( \varphi_{\text{rel}} \right) }}   \\
\chi_{6, 4} &=  -\frac{2 \gamma \sigma_{\Rii}^2 \cos \left( \varphi_{\text{rel}} \right)}{A_{\Rii} (2 \sigma_{\Rii}^2 + A_{\Rii}^2) \sqrt{1 - \gamma^2 \cos^2 \left( \varphi_{\text{rel}} \right) }}    \\
\chi_{6, 6} &=  \frac{\gamma  \sin \left( \varphi_{\text{rel}} \right)}{\sqrt{1 - \gamma^2 \cos^2 \left( \varphi_{\text{rel}} \right)}}.
\end{align}

\begin{widetext}

The congruence transformation of the unbiased CRB yields
\begin{align}
  \boldsymbol{\Sigma}_{\boldsymbol{\hat{\theta}}} \geq    \begin{pmatrix}
\operatorname{CRB}_0 \left[ \hat{c}_{\Ri} \right]  & 0 & 0 & 0 & 0 \\
0 & \operatorname{CRB}_0 \left[ \hat{c}_{\Ri} \right] & 0 & 0 & 0 \\
0 & 0 & \operatorname{CRB}_0 \left[ \hat{A}_{\Ri} \right]  \chi_{3, 3}^2 & 0 & \operatorname{CRB}_0 \left[ \hat{A}_{\Ri} \right]    \chi_{3, 3} \chi_{6, 3} \\
0 & 0 & 0 & \operatorname{CRB}_0 \left[ \hat{A}_{\Rii} \right]  \chi_{4, 4}^2  &  \operatorname{CRB}_0 \left[ \hat{A}_{\Rii} \right] \chi_{4, 4} \chi_{6, 4}\\
0 & 0 & \operatorname{CRB}_0 \left[ \hat{A}_{\Ri} \right]    \chi_{3, 3} \chi_{6, 3}  &  \operatorname{CRB}_0 \left[ \hat{A}_{\Rii} \right] \chi_{4, 4} \chi_{6, 4} & C_{5,5}\end{pmatrix},
\end{align}
where $\operatorname{CRB}_0 \left[ \hat{\theta}_{\ell} \right] $ is the CRB of an unbiased estimators here given in Eq.~\eqref{eq:appendix_unbiased_CRB} and the bottom-right matrix entry is
\begin{align}
C_{5,5} &= \operatorname{CRB}_0 \left[ \hat{A}_{\Ri} \right]     \chi_{6, 3}^2 \nonumber  \\
&+\operatorname{CRB}_0 \left[ \hat{A}_{\Rii} \right]     \chi_{6, 4}^2  \nonumber  \\
&+ \frac{2 \pi}{N_{\text{data}}} \left( \frac{1}{Q_1} + \frac{1}{Q_2}\right) \chi_{6, 6}^2 .
\end{align}

Finally, we obtain the adjusted CRB on the variances of the direct statistical estimators
\begin{align}
\operatorname{CRB} \left[ c_{\alpha} \right] &=\operatorname{CRB}_0 \left[ c_{\alpha} \right]   \\
\operatorname{CRB}\left[ A_{\alpha} \right]&=\operatorname{CRB}_0 \left[ A_{\alpha} \right]\frac{A_{\alpha}^2}{A_{\alpha}^2 + 2 \sigma_{\alpha}^2}  \\
\operatorname{CRB} \left[ \hat{\varphi}_{\text{rel}}  \right]  &=  \operatorname{CRB}_0 \left[ \hat{\varphi}_{\text{rel}}  \right]  \frac{\gamma^2  \sin^2 \left( \varphi_{\text{rel}} \right)}{1 - \gamma^2 \cos^2 \left( \varphi_{\text{rel}} \right)} \nonumber  \\
    &+\operatorname{CRB}_0 \left[ \hat{A}_{\Ri} \right] \left(\frac{2 \gamma \sigma_{\Ri} ^2 \cos \left( \varphi_{\text{rel}} \right)}{A_{\Ri} (2 \sigma_{\Ri} ^2 + A_{\Ri}^2) \sqrt{1 - \gamma^2 \cos^2 \left( \varphi_{\text{rel}} \right) }} \right)^2  \nonumber \\
&+  \operatorname{CRB}_0 \left[ \hat{A}_{\Rii} \right] \left(\frac{2 \gamma \sigma_{\Rii} ^2 \cos \left( \varphi_{\text{rel}} \right)}{A_{\Rii} (2 \sigma_{\Rii}  + A_{\Rii}^2) \sqrt{1 - \gamma^2 \cos^2 \left( \varphi_{\text{rel}} \right) }}  \right)^2  .
\end{align}
As a consequence, biased estimators allow to shrink the variance in exchange for additional bias which is most notably for the relative phase estimator.
Therefore, an unbiased estimator is not necessarily the most precise as can be seen in Fig.\ref{fig:variance_phi_rel}.

\end{widetext}

\bibliography{biblio}

\end{document}